\documentclass[sigconf,10pt]{acmart}

\usepackage{graphicx,grffile}
\usepackage{algorithm, algpseudocode}
\usepackage{multirow}
\usepackage{multicol}
\usepackage{xspace}
\usepackage{tabularx}
\usepackage{ragged2e}
\usepackage{booktabs}
\usepackage{paralist}
\usepackage[american]{babel}
\usepackage[shortlabels]{enumitem}
\usepackage{courier,color,wrapfig}
\usepackage{balance}
\usepackage{enumitem}
\usepackage{epstopdf}
\usepackage{booktabs}
\usepackage{url}
\usepackage{pifont}
\usepackage{subfigure}
\usepackage{tikz}
\usepackage{mathtools}
\usepackage[normalem]{ulem}
\usepackage{amsmath}
\usepackage{etoolbox}
\usepackage{ifthen}
\usepackage[textsize=tiny]{todonotes}
\usepackage{caption}
\usepackage{algorithm}
\usepackage{algpseudocode}
\usepackage{amsmath}
\usepackage{stfloats}

\expandafter\def\expandafter\normalsize\expandafter{%
    \normalsize%
    \setlength\abovedisplayskip{0pt}%
    \setlength\belowdisplayskip{0pt}%
    \setlength\abovedisplayshortskip{-10pt}%
    \setlength\belowdisplayshortskip{0pt}%
}

\makeatletter
\def\maxwidth{\ifdim\Gin@nat@width>\linewidth\linewidth\else\Gin@nat@width\fi}
\def\maxheight{\ifdim\Gin@nat@height>\textheight\textheight\else\Gin@nat@height\fi}
\makeatother
\setkeys{Gin}{width=\maxwidth,height=\maxheight,keepaspectratio}
\makeatletter
\g@addto@macro{\UrlBreaks}{\UrlOrds}
\makeatother

\apptocmd\normalsize{%
\abovedisplayskip=5pt
\abovedisplayshortskip=5pt
\belowdisplayskip=5pt
\belowdisplayshortskip=5pt
}{}{}

\savebox\strutbox{$\vphantom{\dfrac10}$}

\newcommand{\Sysname}{\textsc{CooperCast}\xspace}
\newcommand{\sysname}{\textsc{CooperCast}\xspace}

\newif\ifrevision
\revisiontrue    

\usepackage{xcolor}
\usepackage{todonotes}

\definecolor{phasealog}{HTML}{23836D}   

\DeclareMathDelimiter{(}{\mathopen} {operators}{"28}{largesymbols}{"00}
\DeclareMathDelimiter{)}{\mathclose}{operators}{"29}{largesymbols}{"01}

\newcommand{\etc}{\textit{etc.}\xspace}
\newcommand{\ie}{\textit{i.e.,}\xspace}
\newcommand{\eg}{\textit{e.g.,}\xspace}

\newcommand{\secref}[1]{\S\ref{#1}}
\newcommand{\figref}[1]{Fig.~\ref{#1}}
\newcommand{\tabref}[1]{Table~\ref{#1}}
\newcommand{\algoref}[1]{Algorithm~\ref{#1}}

\newcommand{\fig}[1]{Fig.~#1}

\newcommand\paraspace{\vspace*{0.5ex}}
\providecommand\parab[1]{\paraspace\noindent\textbf{#1}}
\providecommand\parae[1]{\paraspace\noindent\textit{#1}}

\setcopyright{none}
\renewcommand\footnotetextcopyrightpermission[1]{}

\acmYear{2027}

\begin{document}


\title{\Sysname:  Coordinating C-V2X Direct Communication for Cooperative Perception}

\author{Yubin Choi, Ruoshen Mo, Zhaowei Tan, Hang Qiu}
\affiliation{%
  \institution{University of California, Riverside}
  \city{}
  \country{}
  }
\email{{ychoi149,rmo008,ztan,hangq}@ucr.edu}





\renewcommand{\shortauthors}{Y. Choi et al.}

\begin{abstract}

Cooperative perception enables connected and autonomous vehicles to overcome line-of-sight limitations through sensor sharing via Vehicle-to-Everything (V2X) communication.
However, high-fidelity data sharing remains challenging under Cellular V2X~(C-V2X) bandwidth constraints.
Our measurements on commercial radios show that existing cooperative perception systems retain only $0.34$\%--$9.08$\% of their perception gain over C-V2X direct~(PC5) links, with packet loss exceeding $90$\%.
This stems from redundant data and poor channel utilization.
We present \sysname, a network-application co-design for efficient cooperative perception.
Its joint scheduler determines \textit{what} to share, \textit{who} shares it, and \textit{when} to transmit, prioritizing informative features while reducing collisions and idle time.
We implement \sysname using commercial C-V2X radios mounted on vehicles and evaluate it while driving.
\sysname reduces bandwidth demand to \textit{0.16\,Mbps}, a $115$--$462\times$ reduction over state-of-the-art (SoTA) methods, while achieving nearly $5\times$ the perception gain of the best baseline.
It reduces packet loss by $94.28$\% compared to a SoTA baseline, with an average scheduling time of $1.3$~ms and end-to-end latency of $58.4$~ms.

\end{abstract}


\maketitle
\fancyhead[LE,RO]{}

\section{Introduction}
\begin{figure}
    \centering
    \includegraphics[width=0.9\columnwidth]{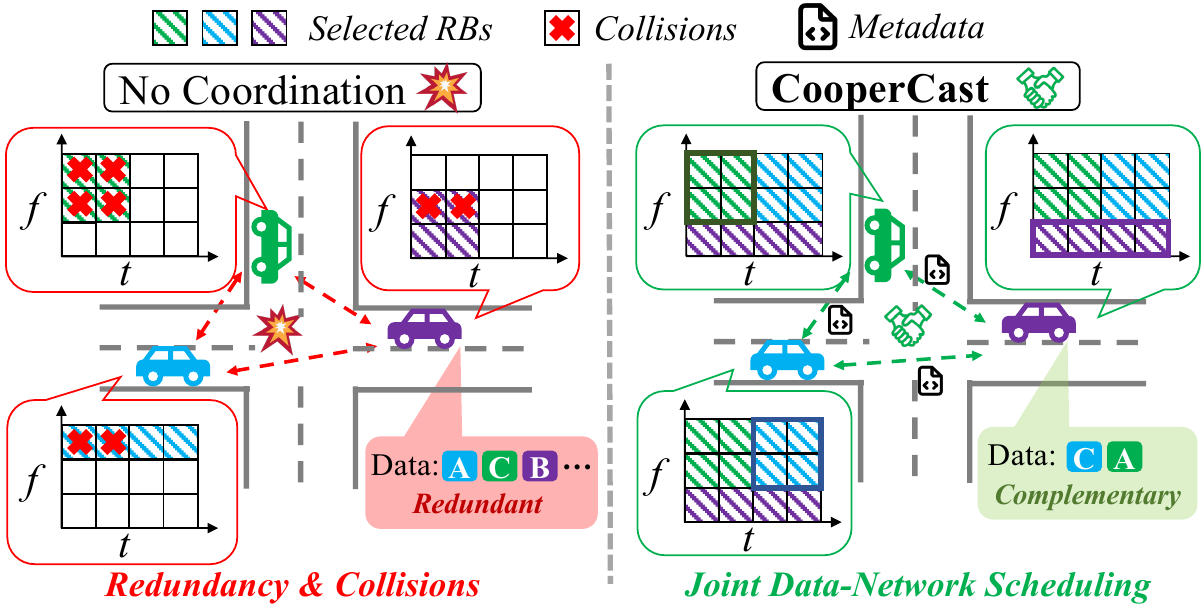}
    \vspace{-4mm}
    \caption{Uncoordinated transmissions waste scarce C-V2X resources through data redundancy and Resource Block~(RB) collisions. 
    \sysname exchanges lightweight visibility metadata to jointly coordinate complementary feature sharing and transmissions.}
    \label{fig:cp_illustration}
    \vspace{-7mm}
\end{figure}

Cooperative perception
enables connected and autonomous vehicles to communicate and exchange sensor data to augment each other's view beyond Line-of-Sight~(LoS) limitations. Recent literature advances the state-of-the-art (SoTA) in this field by improving both the perception accuracy~\cite{v2xvit, cobevt, rao, scorpion} as well as communication efficiency~\cite{Unisense, where2comm, autocast, CooperTrim}. With the help of public cooperative perception datasets and benchmarks~\cite{OPV2V, v2v4real, dair-v2x, Tumtraf, Cooperscene}, the research community has made concrete advancements in both dimensions. However,  a remaining barrier towards wide adoption is examining the feasibility of real-world deployment.

\parab{Demanding workload of cooperative perception.} 
Cooperative perception possesses one of the most demanding workloads: \textit{huge volume} of perception data to be exchanged within an \textit{extremely tight temporal budget} between mobile vehicles for safety-critical vehicular applications. Unlike video streaming or remote operations, which may have a slack on either latency or throughput, the key bottleneck of cooperative perception lies in the conflict of \textit{demanding voluminous data transfer} to maintain perception performance \textit{and short end-to-end delay} to keep data relevant in highly dynamic traffic scenes. 
Both 3GPP and 5GAA define the maximum acceptable \textbf{\textit{end-to-end}} cooperative perception latency to \textit{\textbf{100~ms}}~\cite{3gpp22.186,5GAA-C-V2X-use-case-requirement-vol-2}. 
Out of that end-to-end latency requirement, the sensor processing and fusion already take up the majority of the time, leaving very little budget for communication. 
What exacerbates the problem is that the connection is between two mobile vehicles, which leaves limited options in currently available technologies. 
Conventional LTE/5G communication, even when assisted by edge servers, often incurs 60--80~ms of round-trip latency~\cite{5G_measurement}.

\parab{C-V2X, the ``assumed'' enabling technology.} 
Cellular Vehicle-to-Everything (C-V2X)~\cite{3gpp22.186,3gpp23285} is a 3GPP cellular standard~\cite{3gpp38.300} enabling communication among vehicles, infrastructure, and pedestrians.
Its IEEE 802.11-based alternative, Dedicated Short-Range Communication (DSRC), has been phased out since 2020~\cite{federal2020fcc} and reaches its final sunset in 2026~\cite{FCC_2024_DSRC_Sunset}.
C-V2X has therefore become the mainstream V2X technology~\cite{dot_v2x_init} and the network that cooperative perception systems widely assume~\cite{see-v2x}.
%
%
Specifically, it is the \textit{\textbf{C-V2X direct (PC5)}} communication that meets the tight latency requirement, without traversing all the way through the base station to the core network.

\parab{The mismatch between protocol and payload.}
While assumed to be the enabling technology, C-V2X was not designed for cooperative perception in the first place. As the modern successor of DSRC, C-V2X is designed for lightweight, periodic messages such as Basic Safety Messages (BSM) and Signal Phase and Timing (SPaT) messages~\cite{SAEJ2735}. 
In an ad-hoc setting (Mode 4~\cite{3gpp37.985,SAEJ3161}), these short messages are opportunistically broadcast using Sensing-Based Semi-Persistent Scheduling (SPS). 
SPS is ill-suited for cooperative perception: it reserves small, periodic slots, so a large perception payload must wait for its next reservation while the channel sits idle for most of the scheduling cycle.
%
%
On top of that, SPS has \textit{weak guarantees} of collision avoidance; multiple vehicles can transmit at the same time-frequency slots while respecting existing reservations~(\figref{fig:cp_illustration}).

\parab{The mismatch between availability and demand.} 
Operating in a narrow band at 5.9~GHz, C-V2X has relatively limited capacity. A recent measurement study~\cite{see-v2x} finds that the feasible throughput per vehicle is one to two \textit{\textbf{orders of magnitude}} below what most SoTA cooperative perception systems demand~\cite{Unisense, autocast, EMP}. Even without the protocol limitation mentioned above, there is still a huge gap to fill to meet the demands of current cooperative systems. 
%
%
Hence, while it is one of the best options to meet the latency requirement compared to other technologies, C-V2X is not yet feasible for current cooperative perception systems.  

\parab{Filling the gap from both network and application ends.}
The two mismatches mentioned above motivate a joint re-design between the network and application layers for cooperative perception. 
On the network side, random transmissions and collisions can be mitigated by coordination and scheduling. However, existing scheduling solutions are insufficient when used in isolation. Conventional resource schedulers, such as Wi-Fi and LTE/5G MAC-layer schedulers~\cite{wifi_scheduling,3gpp36.321,3gpp38.321}, allocate time-frequency resources without considering the semantic value of transmitted data. As a result, they may efficiently deliver low-value perception data while wasting scarce C-V2X resources. 
On the application side, vehicles can be more judicious in data selection before sharing. While existing data-selection schemes~\cite{autocast,EMP,Unisense,CooperTrim,where2comm} do reduce shared data volume, they cannot bridge the orders of magnitude bandwidth gap. 
They are also network-agnostic and overlook the unique constraints of C-V2X direct communication, such as SPS and silence periods (\secref{sec:motivation}).

\parab{Contributions.} 
%
In this paper, we address these mismatches by developing \sysname, the first deployable cooperative perception system designed to operate effectively over commercial C-V2X direct (PC5) communication.
As shown in \figref{fig:cp_illustration}, our key insight is that exchanging lightweight visibility metadata allows vehicles to identify complementary observations and coordinate their delivery within limited channel resources.
Building on this insight, \sysname employs a distributed, content-aware joint scheduler~(\secref{sec:design:overview}) on each node  to determine who shares which features and when to transmit, reducing data redundancy and channel contention.
We formalize this as a joint content-resource scheduling problem to maximize cooperative perception gain under C-V2X capacity and transmission constraints.
We show that this problem is NP-hard, and design a practical heuristic algorithm with negligible overhead.
By sharing only object-relevant features and pacing transmissions to fit the channel, \sysname is tailored to the unique C-V2X protocol behavior, reducing bandwidth demand by two orders of magnitude while maintaining superior perception accuracy.
%

\paraspace\noindent
In summary, the paper makes the following contributions:
\vspace{-2mm}
\begin{itemize}[leftmargin=4mm]
    \item Presents the first deployable cooperative perception system that achieves SoTA perception accuracy by using commercial off-the-shelf C-V2X direct communication. 
    \item Identifies unique C-V2X behaviors that are incompatible with the demands of modern cooperative perception systems, raising awareness of critical barriers towards real-world deployment.
    \item Proposes a content-aware data-network joint scheduler designed to mitigate channel under-utilization and data redundancy within C-V2X constraint.
\end{itemize}
\vspace{-2mm}

\noindent Our real-world evaluation (\secref{sec:eval}) shows that \sysname reduces bandwidth demand to \textbf{0.16~Mbps}, a $115$--$462\times$ reduction over SoTA methods and well within the measured C-V2X capacity.
Under constrained C-V2X conditions, \sysname achieves a $44.29$\% AP gain across all scenarios with two to four nodes, nearly $5\times$ that of the best baseline.
\sysname reduces PLR from $97.94$\% under a SoTA baseline to $5.6$\%.
Sensitivity analysis shows that mobility has negligible impact on \sysname, reducing its AP gain by only $1.2$ percentage points relative to the stationary case. 
With an average end-to-end latency of $58.4$~ms and only $1.3$~ms of scheduling time, \sysname demonstrates the practicality of cooperative perception over commercial C-V2X networks.
\section{Background}
\label{sec:back}

\parab{Cooperative Perception.}
Cooperative perception addresses the inherent LoS limitations of onboard sensors (\eg LiDAR, cameras), which fail to detect objects in occluded regions for individual vehicles~\cite{cooperative_perception_review}. 
Based on shared data types, cooperative perception methods fall into three categories.
\textit{Late fusion}~\cite{cooperfuse} shares processed perception results, such as 3D bounding boxes or Sensor Data Sharing Messages (SDSM, SAE J3224~\cite{SAEJ3224}). 
\textit{Early fusion}~\cite{cooper,EMP,autocast} shares raw sensor data with minimal information loss.
\textit{Intermediate fusion}~\cite{v2xvit, OPV2V, Keypoints, Unisense} shares features extracted from raw data.
Existing literature~\cite{cooperative_perception_review} shows that intermediate fusion offers a better trade-off between perception accuracy and bandwidth usage, whereas early fusion requires prohibitively high bandwidth and late fusion cannot fully exploit cooperative vantage points during perception.
Nevertheless, even intermediate fusion faces a substantial gap between bandwidth demand and available communication capacity~\cite{see-v2x}.

\begin{figure}
    \centering
    \includegraphics[width=0.8\columnwidth]{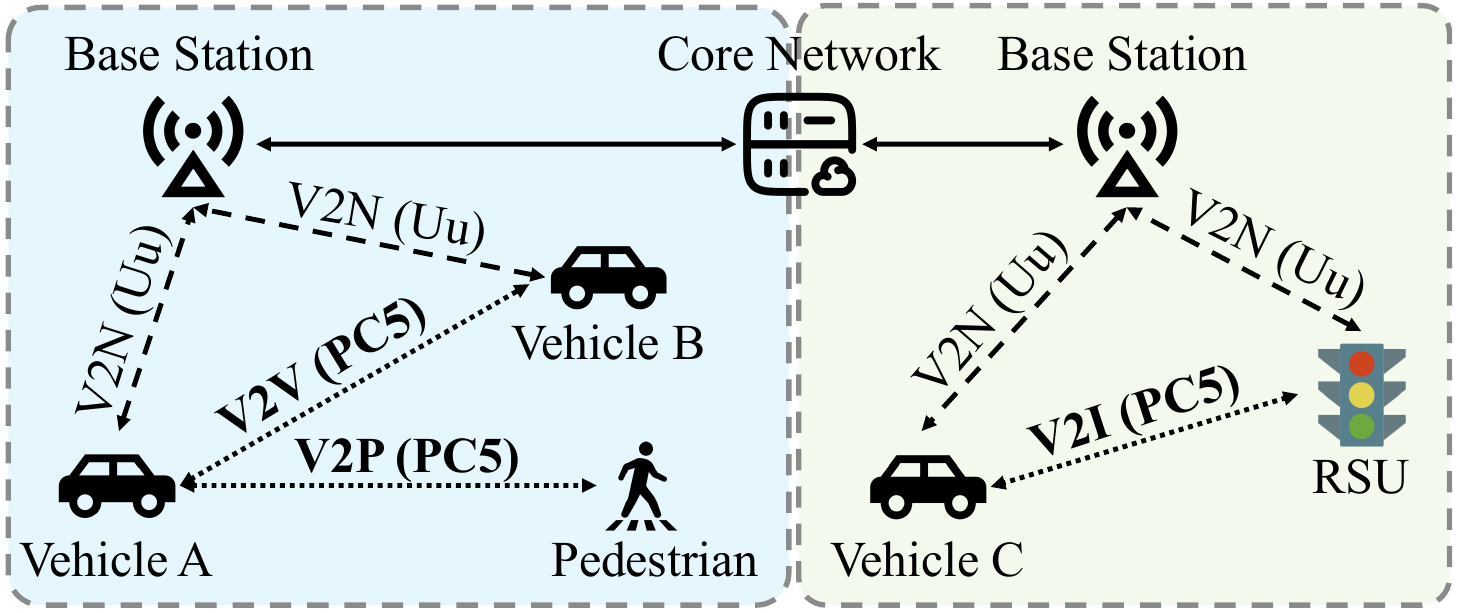}
    \vspace{-3mm}
    \caption{Overview of the C-V2X network, supporting
    cellular-based (Uu) and direct (PC5) communication.}
    \label{fig:C-V2X Overview}
    \vspace{-3mm}
\end{figure}

\noindent\textbf{C-V2X Communication.}
V2X technology enables vehicles to wirelessly communicate with other vehicles, pedestrians, the infrastructure, and the Internet. Following the retirement of \textit{DSRC}, \textit{C-V2X} has become the mainstream V2X standard~\cite{dot_v2x_init}, evolving through 4G LTE and 5G NR releases to deliver the low-latency reliability required for safety-critical vehicular applications.
\fig{\ref{fig:C-V2X Overview}} shows an overview of the C-V2X network, which supports two different communication interfaces: \textit{Uu} and \textit{PC5}. 
%
The Uu interface supports vehicle-to-network~(V2N) links using the LTE/5G protocol stack to provide Internet access, connecting User Equipments (UEs), such as vehicle Onboard Units (OBUs), pedestrian devices, and Road Side Units (RSUs), to the Core Network via Base Stations (BSs) within their coverage areas.

In contrast, the PC5 interface enables direct short-range communication among UEs without involving the BS, making it well-suited for \textit{latency-sensitive} and \textit{safety-critical} vehicular applications. 
By bypassing BSs and the Core Network, PC5 eliminates routing latency, and avoids handover interruptions and associated system overhead.
For vehicular applications based on cooperative perception, such as automated intersection crossing, cooperative lane merging, 5GAA~\cite{5GAA-C-V2X-use-case-requirement-vol-2} specifies very tight latency requirements to leave reaction time for recipients. 
The short latency and the direct communication nature of the PC5 interface make it the most feasible solution to meet that requirement.

\parab{Direct (PC5) Communication.}
PC5 supports direct links between vehicles (V2V), infrastructure (V2I), and pedestrians (V2P). Operating on the 5.9~GHz ITS band, PC5 introduces \textit{sidelink}, a new channel in addition to uplink and downlink~(Uu).
In addition, new physical layer structures, resource allocation algorithms, \etc, are specified in the 3GPP standards~\cite{3gpp22.186,3gpp37.985,3gpp38.331,3gpp38.321,3gpp38.211} to handle the high mobility and the ad-hoc nature of short-range direct communication~\cite{tutorialNRV2X}. In particular, resource scheduling for these cooperative yet mobile agents in dynamic scenes is a challenging research problem.

\begin{figure}
    \centering
    \includegraphics[width=0.68\columnwidth]{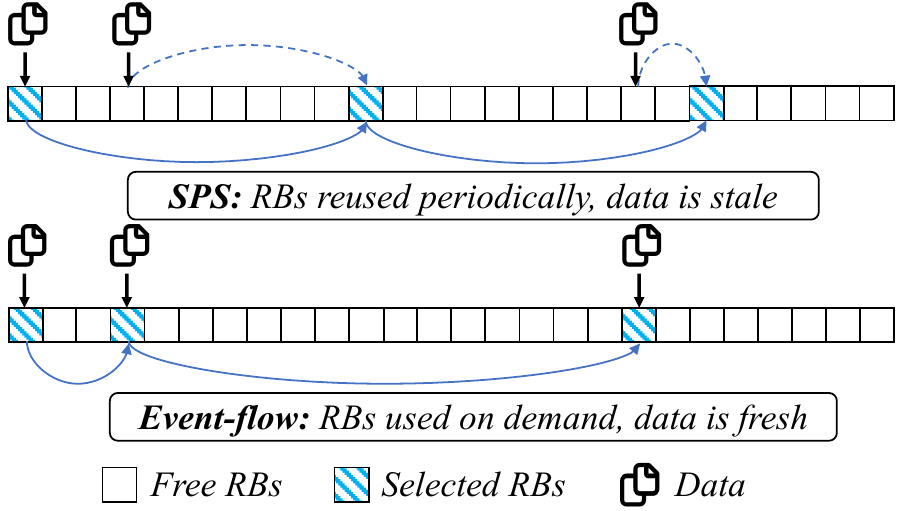}
    \vspace{-4mm}
    \caption{Illustration of C-V2X PC5 SPS and Event-flow.} 
    \label{fig:C-V2X_comm_mode}
    \vspace{-7mm}
\end{figure}

\parab{Resource Scheduling for PC5.}
Inherited from cellular, C-V2X uses Orthogonal Frequency-Division Multiple Access (OFDMA), structuring channel resources as a time-frequency grid. The minimal allocation unit is a \textit{Resource Block} (RB), defined as 12 subcarriers in the frequency domain across a 1\,ms subframe in the time domain, and 10 contiguous RBs form a subchannel.
To avoid interference, it is important to use different RBs for different UEs. However, unlike cellular settings, commercial PC5 radios in out-of-coverage Mode 4 lack a BS to schedule when and on which subchannel each UE transmits.
Instead, PC5 has two distributed transmission choices: SPS and Event-flow (\figref{fig:C-V2X_comm_mode}).

\textit{$\bullet$ SPS:}
A UE using SPS first senses the channel and identifies likely unused resource blocks whose Reference Signal Received Power~(RSRP) falls below a pre-configured threshold.
It also excludes resources reserved by other UEs based on Sidelink Control Information~(SCI), which indicates RB reservations.
The UE then randomly selects and reserves a resource among the remaining candidates, broadcasting SCI to notify neighboring UEs.
Because of the exclusiveness, SPS works well for periodic, fixed-size, and small-volume transmissions, such as Basic Safety Messages (BSMs)~\cite{SAEJ2735} broadcast every 100 ms.
However, it is ill-suited for large cooperative perception payloads, as UEs must wait for their next reserved resources, leaving the channel idle much of the time~\cite{see-v2x}, as shown in \figref{fig:C-V2X_comm_mode}. 
The delay also makes the data stale and outdated, degrading perception accuracy and misleading downstream planning tasks.

\textit{$\bullet$ Event-flow:} Meanwhile, the event-flow option is designed for burst traffic transmission. Similar to SPS, a UE in event-flow will first sense the channel and get the available resource blocks. However, instead of reserving channel resources, it uses the RBs right away whenever data is available. While with a higher risk of collision, event-flow is more suitable for latency-sensitive, large-volume data exchange in cooperative perception.

\section{Motivation and Preliminary Study}
\label{sec:motivation}
Our study is motivated by a core question:
\textit{Can current C-V2X direct communication support cooperative perception?}
To answer this, we construct a hardware-in-the-loop testbed to evaluate SoTA cooperative perception systems over a real-world C-V2X network.

\parab{Hardware Setup.}
We use four commercial off-the-shelf C-V2X radios (Cohda MK6~\cite{cohda}, see \figref{fig:eval_testbed}) to serve as independent network nodes to emulate the communication stack of a participant connected vehicle. We put these radios on the best-suited PC5 interface using the event-flow option. Fed with pre-recorded sensor traces from public cooperative perception datasets, the vehicle nodes then run the SoTA cooperative perception systems to extract and exchange data via C-V2X communication. Meanwhile, we also deploy a software-defined radio~(SDR), USRP B210~\cite{usrp}, to monitor the channel occupancy status.

\parab{Cooperative Perception Systems.}
We evaluate three SoTA cooperative perception systems against \textit{NoFusion} and \textit{Naive} fusion baselines, detailed as follows:
\vspace{-1mm}
\begin{itemize}[leftmargin=4mm]
    \item 
\textbf{NoFusion}: Single-vehicle perception relying solely on its own sensors without collaboration with others. 
\item 
\textbf{Naive}: Periodically broadcasts full LiDAR point cloud data at its frame rate (\eg 10~Hz). 
\item 
\textbf{EMP}~\cite{EMP}: An edge-assisted system using Voronoi partitioning to share LiDAR data of non-overlapping regions.
\item 
\textbf{AutoCast}~\cite{autocast}: A distributed system sharing only the LiDAR points surrounding ``objects of interest''.
\item 
\textbf{UniSense}~\cite{Unisense}: An intermediate fusion system sharing high-certainty features to replace uncertain local features.
\end{itemize}
\vspace{-1mm}
We implemented these methods with C-V2X radio hardware-in-the-loop to evaluate their real-world performance.

\parab{Dataset.}
We utilize the OPV2V dataset~\cite{OPV2V}, a large-scale cooperative perception dataset featuring diverse scenarios. 
OPV2V provides synchronized LiDAR point clouds, 3D bounding box labels, and global positions. 


\begin{table}
\caption{Cooperative perception performance and network throughput under \textit{Unlimited} and \textit{C-V2X (PC5).}
}
\label{tab:diff_methods_performance}
\vspace{-3mm}

\centering
\resizebox{\columnwidth}{!}{
\begin{tabular}{c|cc|cc}
\toprule
\textbf{Method} 
& \multicolumn{2}{c|}{\textbf{Unlimited}} 
& \multicolumn{2}{c}{\textbf{C-V2X (PC5)}} \\

\cmidrule(lr){2-3} \cmidrule(lr){4-5}
& \textbf{Throughput} & \textbf{AP Gain (\%)}
& \textbf{Throughput} & \textbf{AP Gain (\%)} \\

\midrule
NoFusion
& 0 & \textbf{($\mathbf{-}$)} 
& 0 & \textbf{($\mathbf{-}$)} \\

Naive
& 248 Mbps & \textbf{$\mathbf{\uparrow 100.00}$} 
& 1.04 Mbps & \textbf{$\mathbf{-}$} \\

EMP~\cite{EMP} 
& 28.59 Mbps & \textbf{$\mathbf{\uparrow 36.39}$} 
& 1.07 Mbps & \textbf{$\mathbf{\uparrow 0.34}$} \\

AutoCast~\cite{autocast}
& 18.41 Mbps & \textbf{$\mathbf{\uparrow 50.92}$}
& 1.10 Mbps & \textbf{$\mathbf{\uparrow 5.71}$} \\

UniSense~\cite{Unisense} 
& 73.9 Mbps & \textbf{$\mathbf{\uparrow 76.47}$}
& 1.02 Mbps & \textbf{$\mathbf{\uparrow 9.08}$} \\

\bottomrule
\end{tabular}
}
\vspace{-7mm}
\end{table}










\parab{Metrics.}
We define metrics to evaluate cooperative perception performance, network efficiency and resiliency.  
For perception performance, we use \textit{Average Precision~(AP)}, which summarizes detection accuracy across recall levels.
We consider detections with Intersection-over-Union (IoU) $\geq 50\%$ as true positives unless otherwise specified.
We define cooperative perception improvement as $\Delta \text{AP} = \text{AP} - \text{AP}_{\text{NoFusion}}$ measured in percentage points~(pp).
To quantify cooperative perception improvement relative to the ideal setting, we define normalized AP gain as:
$$
\text{AP Gain} =
\frac{\text{AP} - \text{AP}_{\text{NoFusion}}}
{\text{AP}_{\text{Oracle}} - \text{AP}_{\text{NoFusion}}}
\times 100\%,
$$
where $\text{AP}_{\text{NoFusion}}$ represents single-vehicle perception without collaboration, and $\text{AP}_{\text{Oracle}}$ represents ideal cooperation with access to all participants' views without bandwidth or packet-loss constraints.
For network performance, we measure \textit{throughput} as the amount of data exchanged per unit time and \textit{packet loss rate~(PLR)} as the fraction of application-generated packets that fail to reach receivers.

\parab{Preliminary Results.}
\tabref{tab:diff_methods_performance} summarizes the preliminary results. Under an unlimited network, all cooperative perception approaches yield AP gains, ranging from 36.39\% to 76.47\%. However, when put under the real C-V2X network,
they only achieve a minor performance gain of 0.34\%--9.08\%. 
Further analysis reveals two key observations that explain the degraded performance: one lies in the unique C-V2X PC5 network characteristic, the other lies in the application layer.

\subsection{Observation 1: Under-utilized Channel} 
\label{sec:motivation:network}
While theoretical analysis suggests C-V2X data rates up to $25.77$~Mbps~\cite{theory_cv2x_tput}, preliminary measurements show only $\sim$$1$~Mbps, consistent with prior empirical results reporting a maximum of $\sim$$1.6$~Mbps~\cite{see-v2x}.
This throughput falls an order of magnitude below cooperative perception demands, primarily due to resource scheduling constraints that cause ``silence periods'' and packet losses from collisions.

\begin{figure}
    \centering
    \includegraphics[width=\columnwidth]{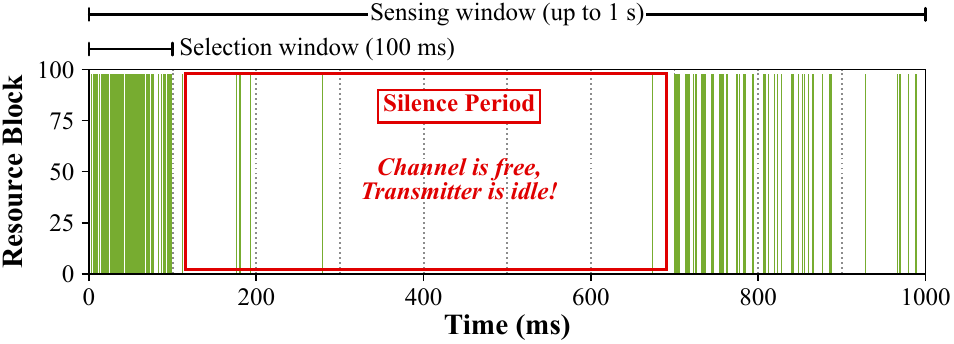}
    \vspace{-8mm}
    \caption{Channel status after an initial burst transmission. Radio enters a silence period, conservatively excluding recently used resources to prevent collisions.}
    \label{fig:half_duplex}
    \vspace{-8mm}
\end{figure}

\parab{Silence Period.}
To isolate the radio's own behavior from collisions, 
we use a two-vehicle setting in which one vehicle transmits and the other only receives, so that no other transmitter competes for resources. In this setting,
we identified a ``silence period'' where the radio stops transmitting after an initial burst. This phenomenon is monitored and logged by the eavesdropping USRP as shown in \figref{fig:half_duplex}. As explained in the standard (SAE J3161~\cite{SAEJ3161}), C-V2X radios select resources periodically (\eg every 100~ms, termed \textit{selection window}). Since event-flow does not reserve the RBs for periodic reuse like SPS, to avoid potential collisions, the radio excludes resources it has recently used from its next selection. This exclusion typically expires after a fixed temporal period (\eg up to 1 second, termed \textit{sensing window}).
Consequently, the silence period leaves time for sensing (half-duplex radios cannot sense and transmit at the same time), and enhances the fairness of channel usage for other participants.  

\figref{fig:half_duplex} validates this behavior. 
When the application attempts to transmit a large payload (\eg intermediate features), the radio rapidly consumes and subsequently ``excludes'' all available resources within the first 100~ms. Then, the radio is forced into a silence period of the remaining hundreds of milliseconds, dropping all subsequent packets, even though the channel is available.

\begin{figure}
\subfigure[Throughput]{
    \centering
    \includegraphics[width=0.45\columnwidth]{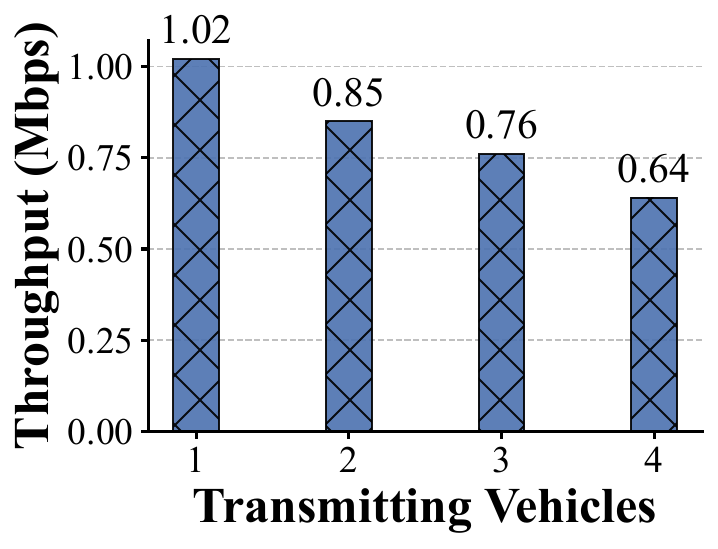}
    \label{fig:motivation_tput_diff}
 
}
\hfill
\subfigure[PLR]{
    \centering
    \includegraphics[width=0.45\columnwidth]{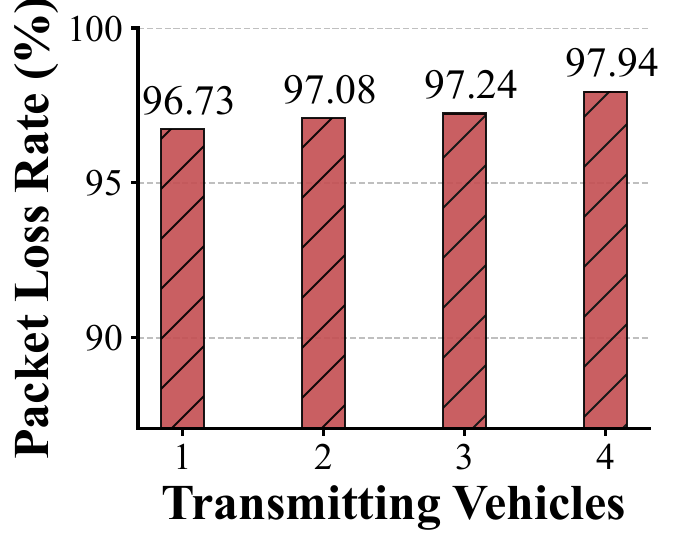}
    \label{fig:motivation_packet_loss_diff}
}
\vspace{-4mm}
\caption{Throughput and PLR with increasing transmitting vehicles, using \textit{UniSense} with C-V2X radios.}
\label{fig:motivation_tputNpacketloss_diff}
\vspace{-8mm}
\end{figure}

\parab{Packet Loss due to Collision.}
In the event-flow option, each transmitter selects resources based solely on local channel sensing results. With high mobility, these sensing results could be inconsistent among transmitters. Even with consistent sensing results, transmitters can choose the same idle RBs in the next selection window. This leads to frequent transmission collisions, particularly when multiple vehicles broadcast large payloads simultaneously. Taking \textit{UniSense} as an example, as shown in \figref{fig:motivation_tputNpacketloss_diff}, when the number of transmitting vehicles increases, the PLR increases, causing effective throughput to collapse. Note that even with a single vehicle transmission, it already exhibits a 96.73\% PLR because of the silence period and the mismatch between the bandwidth demand and the effective C-V2X throughput. 
Nevertheless, the PLR continues to rise as the number of vehicles increases, demonstrating the impact of transmission collision.

\subsection{Observation 2: Data Redundancy}
\label{sec:motivation:app}

As shown in \tabref{tab:diff_methods_performance}, the feasible C-V2X throughput is only 1\% to 6\% of existing methods' demand. Although these systems reduce transmitted data size (compared to Naive), they remain inefficient due to persistent redundancy.
\textit{EMP}~\cite{EMP} spatially partitions point clouds to avoid transmitting overlapping regions but it fails to filter out irrelevant static elements, such as static trees and roadways.
\textit{AutoCast}~\cite{autocast} advances this by limiting sharing to regions surrounding ``objects of interest.'' However, transmitting raw 3D point clouds through early fusion remains inefficient.
\textit{UniSense}~\cite{Unisense} adopts intermediate fusion, converting dense 3D point clouds (3.1 MB per data frame) into feature maps (0.9 MB per data frame), 
preserving the most useful information and achieving the highest AP gain among the baselines. 
However, without feature selection, \textit{UniSense} shares the entire feature map, 
demanding 73.9 Mbps, far above current C-V2X capabilities.

Moreover, redundancy arises not only from unnecessary data shared by individual vehicles but also from \textit{uncoordinated sharing} of duplicates among participating vehicles. Multiple vehicles may share data about the same object or area, or transmit data for regions already visible to receivers. Such transmissions consume scarce network resources without improving perception.
Eliminating this redundancy is challenging because individual vehicles lack a shared view of the collaborative region and cannot determine which data is useful or has already been or will be shared.

\parab{Design Insight.}
In summary, our observations reveal a dual failure across the cooperative perception stack: 1) at the application layer, vehicles exhaust critical network resources by redundantly transmitting overlapping or irrelevant data without coordination; 2) at the network layer, these uncoordinated data bursts lead to frequent transmission collisions and silence periods, severely underutilizing capacity.







\section{\sysname Design}
\label{sec:design:overview}

\begin{figure*}
    \centering
    \includegraphics[width=0.8\textwidth]{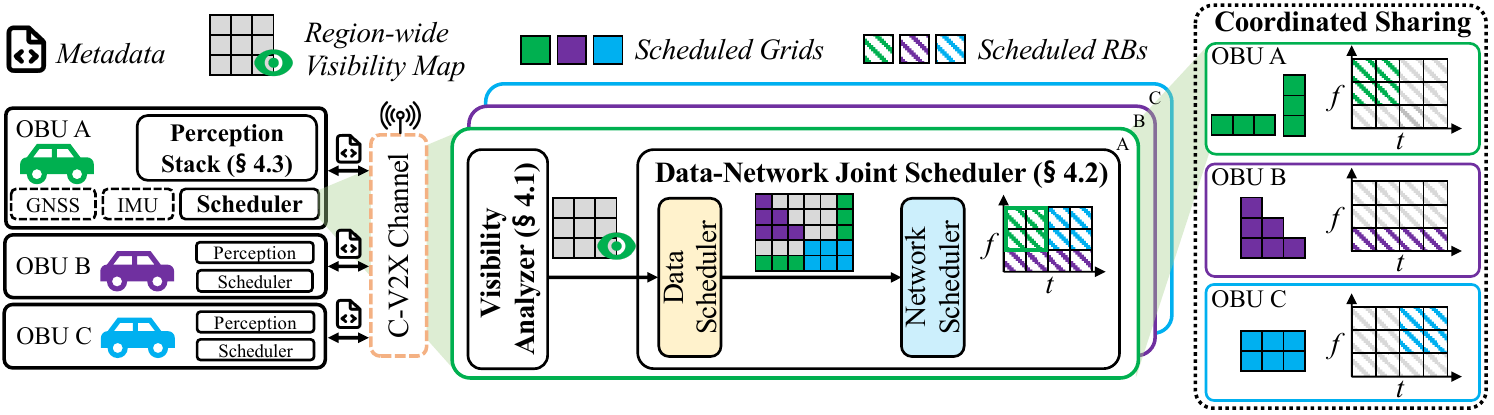}
    \vspace{-4mm}
    \caption{\sysname system architecture. Each vehicle uses exchanged metadata to perform data-network joint scheduling, selecting complementary feature grids and assigning non-overlapping RBs to reduce redundant transmissions and collisions. Beyond vehicles, sensing-capable RSUs can also participate as nodes.}
    \label{fig:system_overview}
    \vspace{-4mm}
\end{figure*}

\parab{Overview.} \sysname is a \textit{network-application co-design} that enables cooperative perception over C-V2X direct communication.
\sysname employs a distributed scheduler on each participating vehicle to jointly select informative data and schedule transmissions.
At the application layer, data selection eliminates redundant transmissions. At the network layer, the scheduler orchestrates C-V2X channel resources to avoid transmission collisions and silence periods.

\figref{fig:system_overview} illustrates the system architecture.
%
Each vehicle broadcasts metadata containing its pose and visibility information to neighboring participants~(\secref{sec:design:metadata}).
Using the received metadata, each vehicle runs a \textit{data-network joint scheduler} (\secref{sec:design:scheduling}). 
The \textit{visibility analyzer} constructs a region-wide visibility map. 
%
The \textit{data scheduler} determines which participant should share which perception features.
The selected features are then passed to the \textit{network scheduler},
which allocates C-V2X RBs according to each participant's transmission demand to avoid collisions and silence periods.
%

Data and network scheduling must be a \textit{joint decision}, as the selected data determines each vehicle's RB allocation. As observed in (\secref{sec:motivation:network}), overloading a transmitter triggers silence periods, significantly reducing channel utilization.
\textit{Therefore, it is critical to spread the selected data across transmitters to raise utilization without sacrificing accuracy.}


The visibility information is generated by an onboard perception stack (\secref{sec:design:perception}).
The stack extracts grid-level intermediate features from raw sensor data and generates a local visibility map for metadata exchange.
Upon receiving shared features, the recipient vehicles fuse these features with their local features to perform object detection.

\subsection{Object Visibility and Metadata}
\label{sec:design:metadata}

The key information for \sysname's coordination is each vehicle's visibility of surrounding objects (\ie vehicles). 
We describe how this information is extracted and exchanged as metadata among neighboring vehicles.

\parab{Object-relevant Features and Visibility Map.}
Our preliminary study (\tabref{tab:diff_methods_performance}, \secref{sec:motivation:app}) shows that existing cooperation methods demand \textit{orders of magnitude} higher bandwidth than C-V2X direct capacity. To close this gap, we seek more bandwidth-efficient cooperation. \textit{What if, in intermediate fusion,  we only share features useful for the perception model, such as those features relevant to objects of interest?} 
To quantify this, we run the PointPillars backbone~\cite{pointpillar} on the OPV2V dataset and count \textit{object-relevant} features, similar to \textit{Where2comm}'s~\cite{where2comm} importance-based feature selection, defined as those whose vehicle-class confidence exceeds the model's detection threshold.
Across all frames, fewer than 1\% of features are object-relevant.
Transmitting only these features reduces the required throughput to under 1.5~Mbps, within the feasible range of C-V2X direct communication.
%

\begin{figure}[!bhpt]
\vspace{-5mm}
\subfigure{
    \centering
    \includegraphics[width=0.3\columnwidth]{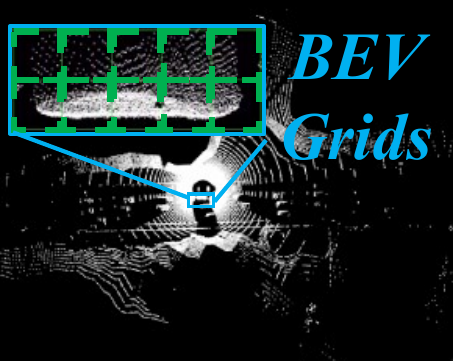}
    \label{fig:design_bev_map}
 
}
\hfill
\subfigure{
    \centering
    \includegraphics[width=0.3\columnwidth]{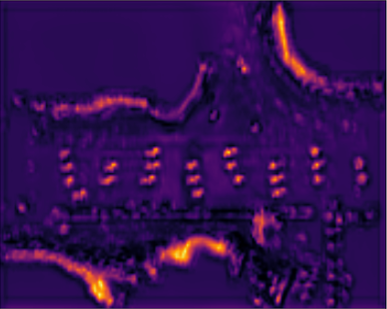}
    \label{fig:design_feature_map}
}
\hfill
\subfigure{
    \centering
    \includegraphics[width=0.3\columnwidth]{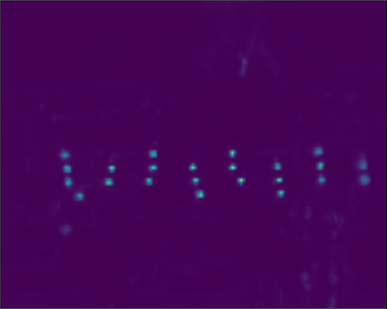}
    \label{fig:design_visibility_map}
}
\vspace{-3mm}
\caption{(a) BEV map (b) Feature map (c) Visibility map. The sparse visibility map identifies object-relevant grids for efficient sharing.}
\label{fig:design_map}
\vspace{-4mm}
\end{figure}

Following this insight, our perception stack (\secref{sec:design:perception}) partitions LiDAR point clouds into a Bird's-Eye-View (BEV) grid map (\figref{fig:design_bev_map}). The object detection model then extracts intermediate features for each grid into a feature map (\figref{fig:design_feature_map}), where each pixel corresponds to a BEV grid.
The feature map is converted into a binary visibility map (\figref{fig:design_visibility_map}), where a pixel is marked ``visible'' only if its corresponding feature is \textit{object-relevant}, indicating useful information for cooperative perception. 
%
The BEV map, feature, and visibility map share identical dimensions determined by the LiDAR's effective sensing range. The feature and visibility maps are updated every 100~ms, matching the LiDAR refresh rate.


\noindent\textbf{Metadata Exchange.}
Each participant broadcasts metadata containing its visibility map, per-grid confidence scores, and pose, allowing the schedulers to build a region-wide view and select transmitters based on confidence (\secref{sec:design:scheduling}).
Pose information is readily available from GNSS and IMU, both common in modern vehicles.
The metadata remains small, typically a few hundred bytes, 
far smaller than a feature packet.
To avoid extra transmissions, each participant prepends its metadata to its scheduled features.
Participants without scheduled features are given dedicated metadata slots at the start of the next window, ordered by the schedule.
Since scheduling is performed independently at each vehicle, all participants use a common GNSS-synchronized deadline to align their scheduling inputs.
Only metadata received before this deadline is considered; late arrivals are discarded.

\noindent\textit{\textbf{Metadata Loss Compensation}.}
Even with scheduled transmissions, metadata can be lost due to channel fading as vehicles move.
Missing metadata may exclude a participant from scheduling, or lead to inconsistent schedules among vehicles (further discussed in \secref{sec:discussion}).
To mitigate this, \sysname extrapolates from the participant's metadata from the previous windows and estimates its current pose and metadata to ensure participation and consistency.
%

\parab{Collaborative Region.}
For participants to benefit from coordinated sharing with robust metadata delivery, vehicles must be within the effective C-V2X communication range ($R$) of each other.
Following the \textit{collaborative region} introduced by \textit{AutoCast}~\cite{autocast}, we filter vehicles outside a circle of radius $R/2$ anchored at a fixed location, such as an intersection, ensuring that any two vehicles within it are at most $R$ apart.
We focus on scheduling within a single collaborative region and discuss inter-region interference in~\secref{sec:discussion}.

\noindent\textbf{Visibility Analyzer.} The visibility analyzer collects metadata reported by all participants, constructs a region-wide visibility map, and feeds it into the scheduler.
Using vehicle poses in the metadata, the analyzer transforms the local grid indices into a unified regional grid~\cite{Unisense, autocast}. 
However, due to localization errors, transformed grids that represent the exact same physical location may slightly misalign. To mitigate that, \sysname applies DBSCAN clustering~\cite{dbscan} to group physically proximate grids, merges them into a common grid, and optimizes clustering to align the maps across the collaborative region.


\subsection{Data-Network Joint Scheduler}
\label{sec:design:scheduling}


Based on the region-wide visibility map produced by the analyzer, the scheduler determines \textit{which feature} to share, \textit{who} to share it, and \textit{which RB} to use. In this section, we first introduce the scheduling workflow, then mathematically formulate the joint scheduling problem, and finally introduce an approximation algorithm that schedules in real time.


\parab{Scheduler's Workflow.} 
The scheduler operates in accordance with the C-V2X resource \textit{selection window}~\cite{SAEJ3161}, typically 100~ms in commercial radios.
Each vehicle's visibility analyzer aggregates metadata received during window $t-1$ for scheduling in window $t$.
Based on this information, each vehicle locally computes its data-network joint schedule and transmits selected features using its allocated RBs.


\parab{Problem Formulation.}
We now formalize the scheduling problem. Let $\mathcal{N} = \{1, \dots, N\}$ be the set of participants within the collaborative region. The region can be segmented into a set of BEV grids $G = \{g_1, \dots, g_K\}$. Based on the local sensor data, each participant $i$ has an observable subset of grids $O_i \subseteq G$, which is physically constrained by its sensing range.
For every grid $k \in O_i$, participant $i$ extracts a corresponding intermediate feature vector $f_{i,k}$. Even if multiple participants observe the same spatial grid ($k \in O_i \cap O_j$), their extracted features $f_{i,k}$ and $f_{j,k}$ are distinct due to differing viewpoints and sensor noise. In terms of the C-V2X spectrum, all participants share the channel with a total capacity of $C$ bytes per \textit{selection window}. Each feature $f_{i,k}$ from one grid requires the same $\beta$ bytes for transmission.

The scheduler determines a set of transmission instructions $\mathcal{S} = \{s_1, s_2, \dots \}$. Each instruction $s_j = (i, \mathcal{F}_i, \mathcal{B}_i)$ indicates that participant $i$ is scheduled to transmit a set of features $\mathcal{F}_i \subseteq \{f_{i,k} \mid k \in O_i\}$ using a specific set of RBs $\mathcal{B}_i$ within the selection window. 
Participants not included in $\mathcal{S}$ do not transmit features.
%
Each vehicle locally computes its schedule from received metadata, with missing reports handled through metadata loss compensation (\secref{sec:design:metadata}).
The set of features scheduled to be delivered to participant $i$ is defined as $F^{recv}_i = \{f_{j,k} \mid (j, \mathcal{F}_j, \mathcal{B}_j) \in \mathcal{S}, f_{j,k} \in \mathcal{F}_j, j \neq i\}$. The recipient then uses its own local feature map $M_i$ to generate a fused feature map $M^{fused}_i = \mathrm{Fuse}(M_i, F^{recv}_i)$. 

Our goal is to maximize the mean average precision (mAP)
$$\arg\max_{\mathcal{S}} \left( \frac{1}{N} \sum_{i=1}^{N} AP\left( \mathrm{Obj}(M^{fused}_i) \right) \right)$$
across all participants, where $AP(\cdot)$ denotes the average precision metric defined in \secref{sec:motivation}, and $\mathrm{Obj}(\cdot)$ denotes the object detection function that takes a feature map as input and outputs a set of detected objects and their 3D bounding boxes.

\textit{To jointly address the aforementioned data redundancy and C-V2X direct communication characteristics, the scheduler must eliminate redundant transmissions, respect channel capacity, and avoid interference and silence periods. }
Therefore, we define the schedule $\mathcal{S}$ to be valid only if it satisfies the following constraints:

\parae{$\bullet$ Capacity.} The total size of all scheduled transmissions must not exceed the channel capacity: $\sum_{(i, \mathcal{F}_i, \mathcal{B}_i) \in \mathcal{S}} |\mathcal{F}_i| \cdot \beta \leq C$.

\parae{$\bullet$ Collision-free.} 
No two scheduled transmissions may share the same RBs: $\mathcal{B}_i \cap \mathcal{B}_j = \emptyset, \forall i \neq j$.

\parae{$\bullet$ Silence Period Avoidance.} To prevent the C-V2X radio from entering the silence period, the scheduled transmission must avoid recently used RBs.
Let $\mathcal{H}_i$ denote the union of RBs utilized by participant $i$ over the previous $\mathcal{W}$ consecutive selection windows.
Then, the currently assigned RBs must not overlap with this historical exclusion set: $\mathcal{B}_i \cap \mathcal{H}_i = \emptyset$.

\parae{$\bullet$ Redundancy.} To avoid redundant transmissions, the union of all scheduled transmissions must not contain duplicate grids at the same physical location:$\forall (i, \mathcal{F}_i, \mathcal{B}_i)$, $(j, \mathcal{F}_j, \mathcal{B}_j) \in \mathcal{S}$, $L(\mathcal{F}_i) \cap L(\mathcal{F}_j) = \emptyset \text{ if } i \neq j$,
where $L(\cdot)$ returns the corresponding region-wide grid indices.

\parab{Remark:}
This joint data and network scheduling formulation is a variation of the \textit{Multiple-Choice Multi-Dimensional Knapsack Problem} (MMKP). In our context, the ``knapsacks'' represent the discrete, collision-free available RBs. The candidate ``items'' are the grid features $f_{i,k}$, where the ``value'' of an item is its non-linear contribution to the $AP$, and its ``weights'' are its byte size $\beta$ and the specific RBs $\mathcal{B}_i$ needed to transmit it. 
The redundancy constraint enforces the ``multiple-choice'' property, requiring the scheduler to select at most one transmitter from a set of candidates observing the same grid. 
MMKP is NP-hard~\cite{mmkp}, making exact real-time scheduling computationally expensive.
What exacerbates the problem is that $\mathrm{Obj}(\cdot)$ is a deep learning method; the relationship between an individual shared feature vector $f_{i,k}$ and the final detection output is non-linear and context-dependent. The scheduler cannot exhaustively evaluate all possible sharing combinations in real time. The prohibitive complexity necessitates a real-time solution.

\noindent\textbf{Approximation with Region-wide Visibility.}
Given the computational complexity of joint scheduling, finding a globally optimal schedule $\mathcal{S}$ within the strict 100\,ms cooperative perception window is infeasible. To enable real-time operation, \sysname adopts heuristic approximation.

The core intuition of \sysname's scheduler is to prioritize grids $g_k$ with the lowest visibility across participants, representing areas most ``blind'' to other vehicles, and assign them to the most confident observers. Since the visibility map applies a strict filtering criterion (\secref{sec:design:perception}), candidate observers have already passed the detection threshold.
Rather than directly optimizing average precision, this approximation uses region-wide visibility to identify informative feature subsets that can improve perception accuracy across participants.

\paraspace\noindent
We describe the procedure (\algoref{alg:cooper_schedule_v3}) in three phases:

\parae{$\bullet$ Phase 1: Region-wide Visibility Ranking.} The scheduler scans $V^{region}$ to identify grids that are occluded for the majority of participants. For each grid $g_k$, the scheduler calculates the visibility count $\sum_{i \in \mathcal{N}} v_{i,k}$. It then generates a candidate grid list $\mathcal{G}$ by ranking these grids in ascending order of their visibility count. Grids with the lowest visibility are prioritized for sharing, as they represent the most critical information gaps for the participant group.

\parae{$\bullet$ Phase 2: Transmitter Selection.} For each grid $g_k \in \mathcal{G}$, the scheduler identifies the set of potential transmitters $\mathcal{I}_k = \{i \mid v_{i,k} = 1\}$ who have visibility into this grid. The scheduler selects the participant $i \in \mathcal{I}_k$ with the highest confidence score for grid $g_k$ to be the transmitter. To avoid triggering silence periods, the scheduler must prevent over-saturation of a single participant's transmission budget. Hence, the scheduler monitors the size of the transmitting feature set for each participant. If adding another grid to $\mathcal{F}_i$ would exceed the participant's available resources budget, the scheduler evaluates the next best candidate in $\mathcal{I}_k$. This results in a set of instructions $(i, \mathcal{F}_i)$.

\parae{$\bullet$ Phase 3: Transmission Assignment.} In the final phase, the scheduler allocates RBs to the data assignments $(i, \mathcal{F}_i)$. 
Each vehicle's scheduler maintains a local history of previous RB allocations and uses it to opportunistically assign available RBs $\mathcal{B}_i$ for transmission.
This allocation strictly enforces the collision-free condition by ensuring assigned RBs are mutually exclusive ($\mathcal{B}_i \cap \mathcal{B}_j = \emptyset$). 
Furthermore, it considers silence period constraint by ensuring the current assignment does not overlap with recently assigned RBs $\mathcal{B}_i \cap \mathcal{H}_i = \emptyset$. 
This phase yields the final decision $\mathcal{S}$. 

\begin{algorithm}[t]
\caption{Visibility-Based Scheduling}
\label{alg:cooper_schedule_v3}
\begin{algorithmic}[1]
\footnotesize
\Require Region-wide visibility map $V^{region}$, received metadata, local scheduling history $\mathcal{H}$
\Ensure Scheduling instructions $\mathcal{S}$

\State $\mathcal{S} \gets \emptyset$; $\mathcal{G} \gets \emptyset$

\Statex \textcolor{phasealog}{\Comment{Phase 1: Region-wide Visibility Ranking}}
\ForAll{$g_k \in V^{region}$}
    \If{$0 < \sum_{i \in \mathcal{N}} v_{i,k} < N$}
        \State $\mathcal{G} \gets \mathcal{G} \cup \{g_k\}$
    \EndIf
\EndFor
\State Sort $\mathcal{G}$ by ascending visibility count

\Statex \textcolor{phasealog}{\Comment{Phase 2: Transmitter Selection}}
\State $\mathcal{F}_i \gets \emptyset,\ \forall i \in \mathcal{N}$
\ForAll{$g_k \in \mathcal{G}$}
    \State $\mathcal{I}_k \gets \{i \mid v_{i,k} = 1\}$
    \State Sort $\mathcal{I}_k$ by descending confidence score
    \ForAll{$i \in \mathcal{I}_k$}
        \If{$(|\mathcal{F}_i| + 1)\beta \leq \Call{ResourceBudget}{i}$}
            \State $\mathcal{F}_i \gets \mathcal{F}_i \cup \{f_{i,k}\}$
            \State \textbf{break}
        \EndIf
    \EndFor
\EndFor

\Statex \textcolor{phasealog}{\Comment{Phase 3: Transmission Assignment}}
\ForAll{$i \in \mathcal{N}$ s.t. $\mathcal{F}_i \neq \emptyset$}
    \State $\mathcal{B}_i \gets \Call{AllocateRBs}{\mathcal{H}, \mathcal{S}, \mathcal{F}_i}$
    \State $\mathcal{S} \gets \mathcal{S} \cup \{(i,\mathcal{F}_i,\mathcal{B}_i)\}$
\EndFor
\State \Call{UpdateHistory}{$\mathcal{H},\mathcal{S}$}
\State \Return $\mathcal{S}$
\end{algorithmic}
\end{algorithm}

\subsection{The Perception Stack}
\label{sec:design:perception}

\begin{figure}
    \centering
    \includegraphics[width=\columnwidth]{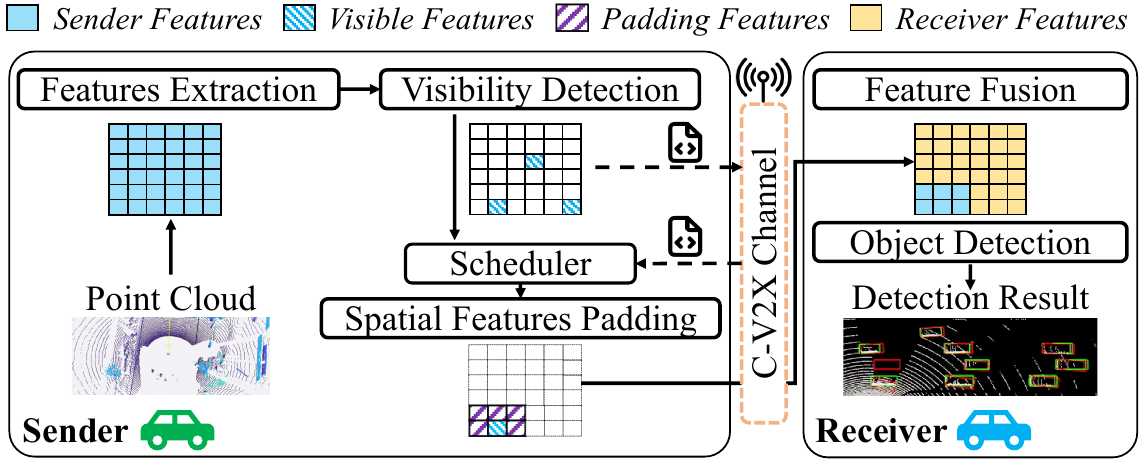}
    \vspace{-5mm}
    \caption{Perception stack overview.}
    \label{fig:perception_stack}
    \vspace{-5mm}
\end{figure}

In this subsection, we detail \sysname's perception stack, 
from feature extraction to cooperative perception through feature fusion.
\figref{fig:perception_stack}  illustrates the perception stack. From the sender's perspective, the perception stack begins with \textit{Feature Extraction}, where raw LiDAR point cloud data are converted into a compact feature map representation.
Next, \textit{Visibility Detection} identifies visible grids and generates a visibility map, which is broadcast as metadata.
Using metadata received from neighboring vehicles, each vehicle locally computes a schedule and transmits selected features with \textit{spatial padding} to compensate for transmission latency and object motion.
With padded features, recipients perform \textit{Feature Fusion} and \textit{Object Detection} to generate 3D detections.

\parab{Feature Extraction.}
\sysname encodes raw 3D sensor data into a compact 2D feature map of size $H \times W$. 
Each grid corresponds to a $0.8\,\text{m} \times 0.8\,\text{m}$ area and is represented by a $C$-dimensional intermediate feature vector $f_{i,k}$.
Exploiting the inherent sparsity of \textit{object-relevant} data,
we further reduce the size by applying a 2D auto-encoder. This achieves a $64\times$ channel compression ratio with negligible degradation in downstream detection accuracy~\cite{OPV2V}.

\parab{Visibility Detection.}
As defined earlier (\secref{sec:design:metadata}), \sysname leverages the classification confidence score from the object detection backbone to decide which grids are \textit{visible} with minimum latency overhead. The model computes a confidence score $s_{i,k}$ to indicate the likelihood of whether a grid $g_k$ in the feature map belongs to a specific object class. 
A grid is considered visible ($v_{i,k}=1$) if $s_{i,k} > \tau$, where $\tau$ is a confidence threshold defined by the detection head. Consequently, each grid in the visibility map is associated with both its extracted features and visibility status.

\parab{Spatial Features Padding.}
Scheduling decisions use visibility maps from frame $t-1$, while data transmission occurs in frame $t$. The resulting spatial misalignment depends on both this temporal gap and object motion. 
Since the transmitter also moves, an object shifts within the transmitter's grid by its motion relative to the transmitter.
For example, a vehicle traveling at $10$ m/s (22 mph, 36 km/h) moves $1.0$ m over a $100$ ms selection window,
more than one grid cell.
The scheduler assigns a padding level $r \in \mathbb{N}_{\ge 0}$ to each decision, expanding a target grid $(x,y)$ to its $r$-hop neighborhood $[x-r, x+r] \times [y-r, y+r]$. 
Here, $r=0$ disables padding, while $r=2$ can accommodate the displacement in the example.
%

\parab{Feature Fusion.}
Each feature map grid corresponds to a physical location, but the same location may have different grid indices across vehicles. Upon receiving features, the receiver uses GNSS and IMU information to transform them into its local coordinates. Features within the receiver's sensor range are fused with corresponding local features using the element-wise maximum, while those outside are discarded. The scheduler prioritizes transmitters with higher confidence scores.

\parab{Object Detection.}
\sysname employs the Single Shot Detector (SSD) head from PointPillars~\cite{pointpillar}. The fused 2D feature map undergoes 2D convolutions to regress 3D bounding boxes, followed by Non-Maximum Suppression (NMS) to remove overlapping predictions 
of detected objects.

\section{Evaluation}
\label{sec:eval}

\parab{Implementation.}
We implemented \sysname in 16.6K lines of Python, including the distributed data-network joint scheduler and cooperative perception stack.
We also developed a custom UDP-based broadcast protocol using Qualcomm's \textit{acme} toolkit for data sharing over C-V2X radios.
Due to the closed-source firmware of commercial radios, user-space applications cannot explicitly select RBs for transmission.
To implement network scheduling, we fix the payload size to $2{,}100$ bytes, causing the radio to occupy all available RBs within a single subframe.
Our prototype thus evaluates temporal scheduling on commercial radios, while frequency-domain scheduling remains a potential extension (\secref{sec:discussion}).

\begin{figure}
    \centering
    \includegraphics[width=0.86\columnwidth]{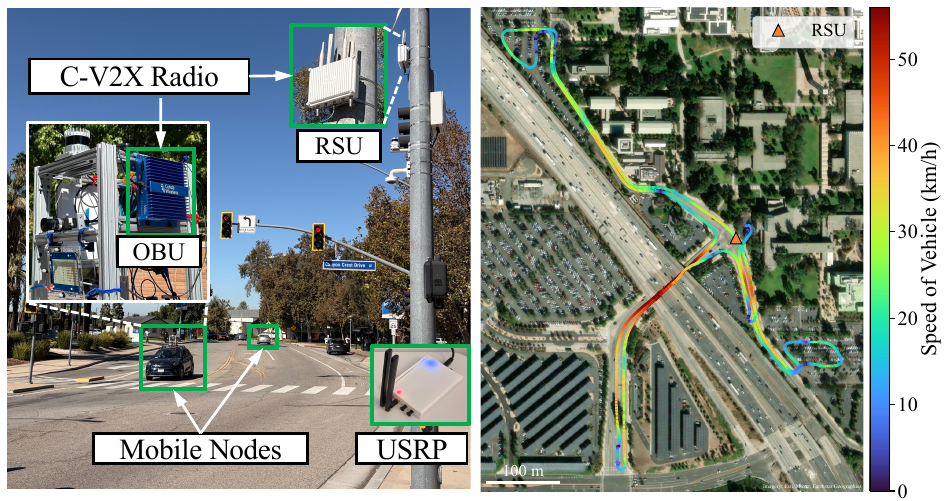}
    \vspace{-4mm}
    \caption{Field testbed~(left) and trajectories~(right).}
    \label{fig:eval_testbed}
    \vspace{-7mm}
\end{figure}

\parab{Field Testbed.}
We built a hardware-in-the-loop testbed at an outdoor intersection (\figref{fig:eval_testbed}), comprising four C-V2X nodes: three vehicle OBUs and one RSU mounted on a traffic tower.
Three nodes are visible in the figure, while the fourth is located at the camera position.
Based on our empirical measurement (see Appendix~\secref{sec:appendix_distance}), we set a 150~m collaborative region, and evaluate stationary and moving vehicles, including Non-Line-of-Sight~(NLoS) conditions.
This testbed supports our end-to-end performance, mobility, scheduler ablation, and latency evaluations using C-V2X radios.

\parab{Experimental Setup.}
Each node consists of a Cohda MK6 C-V2X radio~\cite{cohda}, a laptop, and a GNSS antenna.
The laptop features an Intel Core i7-13620H CPU, NVIDIA RTX 4060 GPU (8~GB VRAM), and 32~GB RAM, running Ubuntu 22.04 LTS with PyTorch 1.13.1 and CUDA 11.7.
Each laptop controls its radio, runs \sysname, and collects evaluation traces.
The Cohda MK6 supports 3GPP Release 15 C-V2X~\cite{3gpp23285} and operates as a transceiver.
The number of active vehicle radios matches the number of vehicles in each scenario.
Unless otherwise specified, all radios use 5~dBi antennas, transmit at 20~dBm, and operate in \textit{event-flow} mode over a 20~MHz channel.
All radios are synchronized via GNSS, while each laptop's clock is synchronized to its radio through PTP~\cite{linuxptp}, providing a common time reference for trace collection and latency measurement.
We reuse the baselines, datasets, and metrics from the preliminary study (\secref{sec:motivation}).
For sensitivity analyses that vary factors difficult to control in the field, we use trace-driven emulation, which replaces only the radio link with packet loss models derived from our measurements.

%


\subsection{End-to-end Performance}
\label{e2e_performance}
\begin{figure}
    \centering
    \includegraphics[width=0.79\columnwidth]{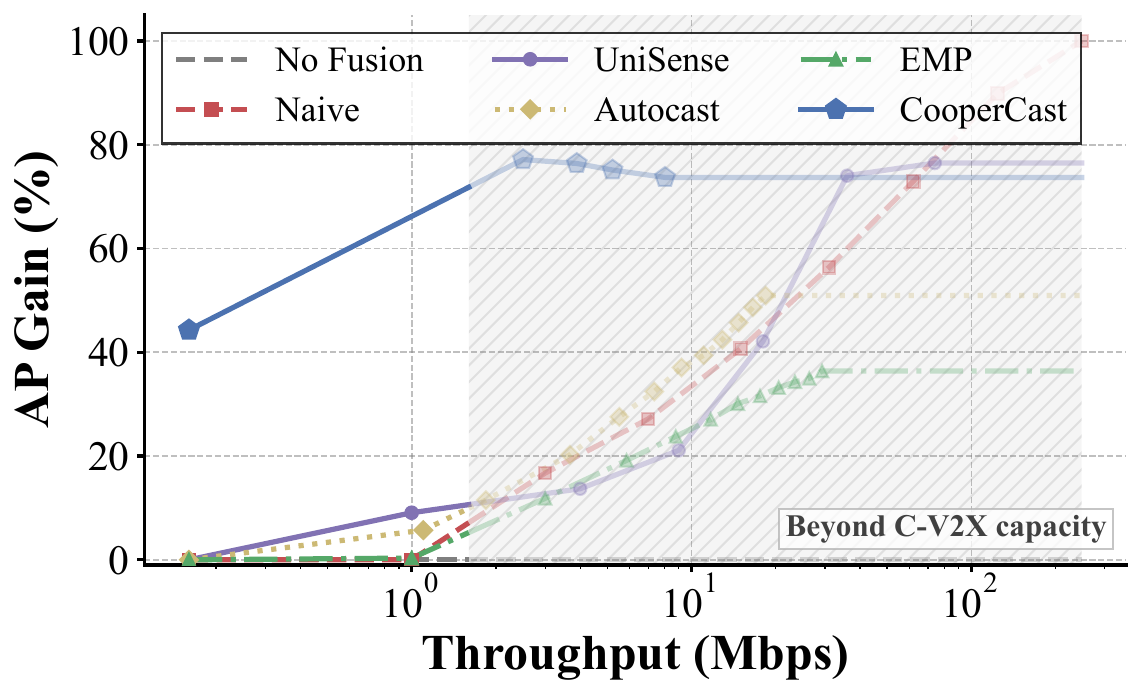}
    \vspace{-3mm}
    \caption{\sysname achieves higher perception gains than existing methods within C-V2X capacity and continues to improve with additional bandwidth.}
    \label{fig:eval_main_results}
    \vspace{-6mm}
\end{figure}

\begin{figure}[t!]
\subfigure[AP Gain]{
    \centering
    \includegraphics[width=0.47\columnwidth]{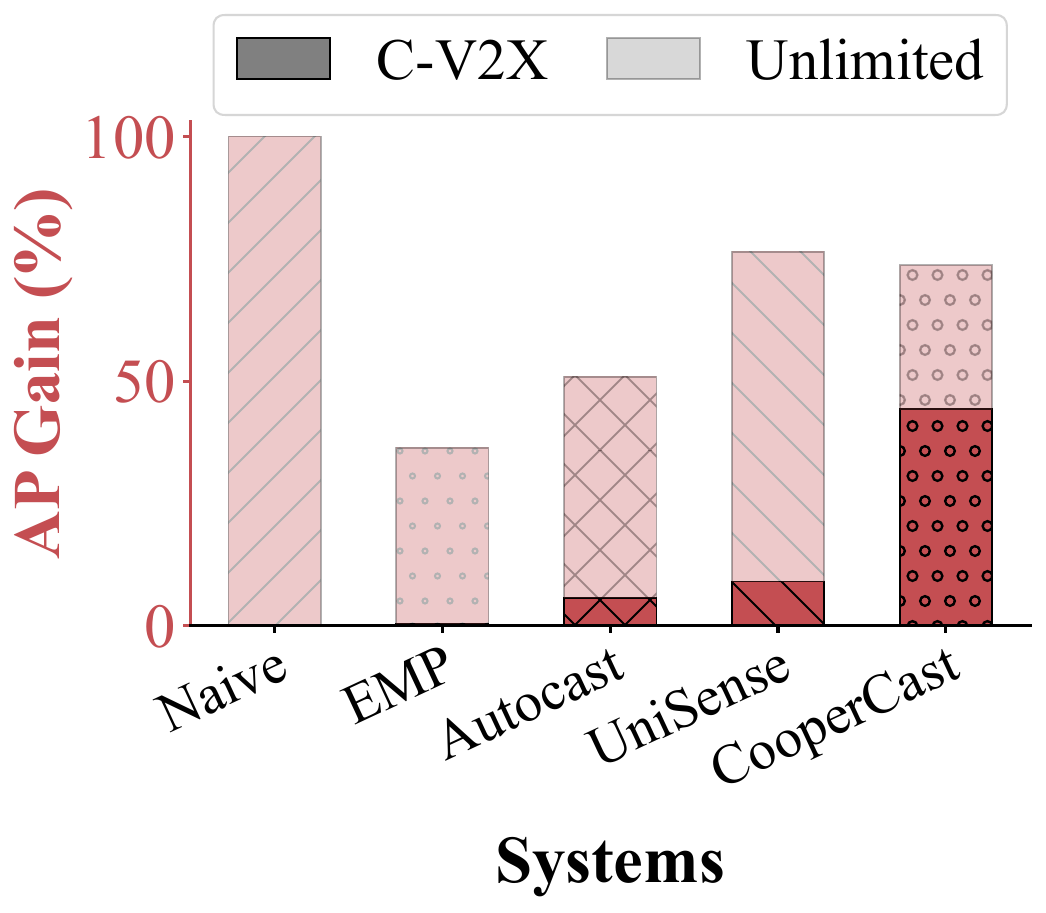}
    \label{fig:fig11_1}
 
}
\hfill
\subfigure[Throughput]{
    \centering
    \includegraphics[width=0.47\columnwidth]{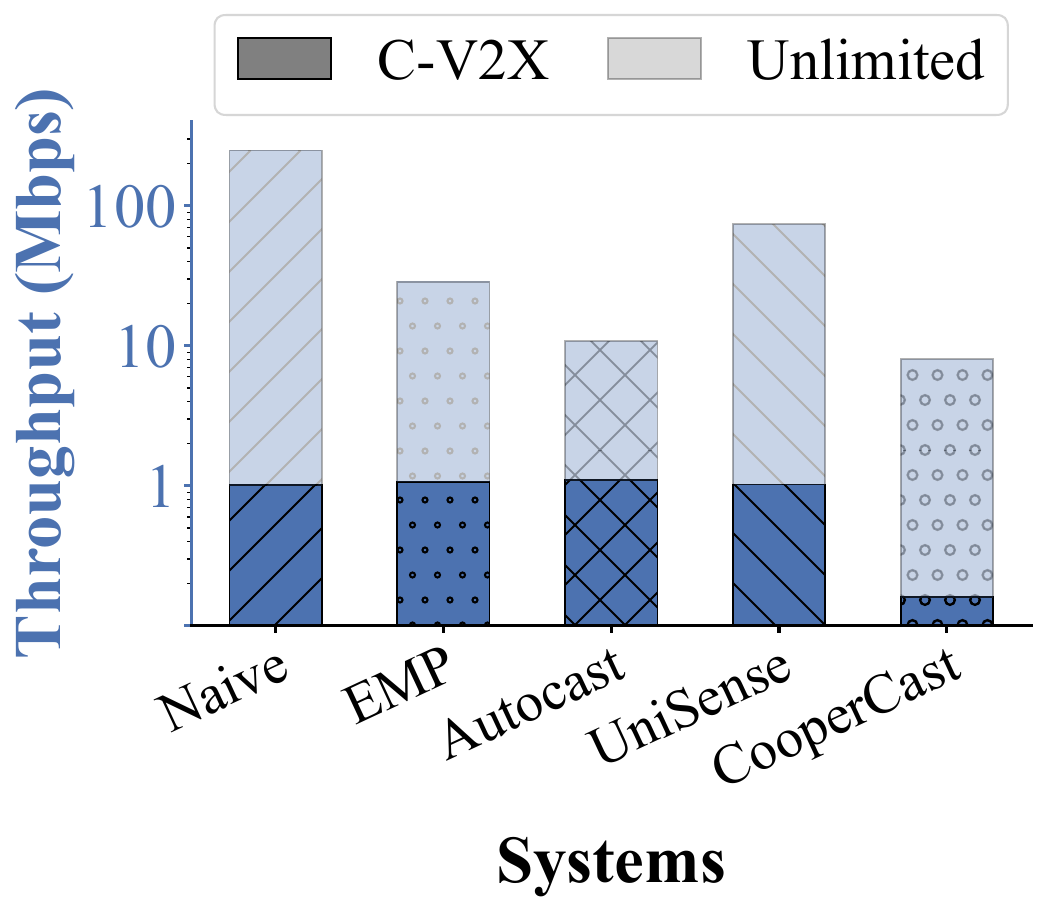}
    \label{fig:fig11_2}
}
\vspace{-5mm}
\caption{AP gain, throughput under C-V2X/unlimited network. \sysname keeps its gain within C-V2X.}
\label{fig:eval_recv_ratio}
\vspace{-3mm}
\end{figure}

We measure the perception performance of \sysname and baselines under different network conditions, from constrained C-V2X network to unlimited network. 
\figref{fig:eval_main_results} and \figref{fig:eval_recv_ratio} summarize the results with spatial padding $r=0$.
%

\parab{Feasible Performance under C-V2X.} As illustrated in \figref{fig:eval_main_results}, most systems show only marginal improvement over the NoFusion baseline when operating under the extreme throughput constraints of C-V2X direct communication (the non-shaded region), ranging from 0.34\% to 9.08\%.
In contrast, \sysname achieves an overall performance gain of 44.29\% under the constrained C-V2X condition, which is 5$\times$ higher than the compared baselines.
This difference is further clarified in \figref{fig:eval_recv_ratio}, which compares the AP gain and throughput under unlimited network versus under C-V2X direct communication for each system.
While existing systems require a throughput that significantly exceeds the C-V2X direct communication capacity, only \sysname stays within the C-V2X throughput limits.
\sysname eliminates redundant data and fully utilizes the channel by leveraging the data-network joint scheduler, which prioritizes the transmission of the most important features and mitigates transmission collisions and silence periods.


\parab{Performance beyond C-V2X Capacity.}
Although \sysname is designed for constrained C-V2X direct communication, its benefits extend to higher network capacity. With more capacity, \sysname can share additional features through spatial padding to further improve perception accuracy.
As shown in \figref{fig:eval_main_results}, \sysname continues to improve beyond the feasible C-V2X region, outperforming all baselines except Naive and reaching a maximum AP gain of 77.14\% under the unlimited-network condition.
However, AP gain does not increase monotonically with spatial padding. Excessive padding may introduce less relevant neighboring features that interfere with the ego vehicle's local features during fusion, slightly reducing detection accuracy. We further analyze this effect in \secref{subsec:sensitivity}.
%
Notably, \textit{EMP} achieves only 36.39\% AP gain even with unlimited bandwidth, as its focus on non-overlapping regions may exclude useful observations of occluded objects in overlapping areas. This underscores the importance of visibility-aware data selection beyond bandwidth reduction.


\begin{figure*}[t]
    \centering

    \begin{minipage}[t]{0.22\textwidth}
        \centering
        \includegraphics[width=\linewidth]{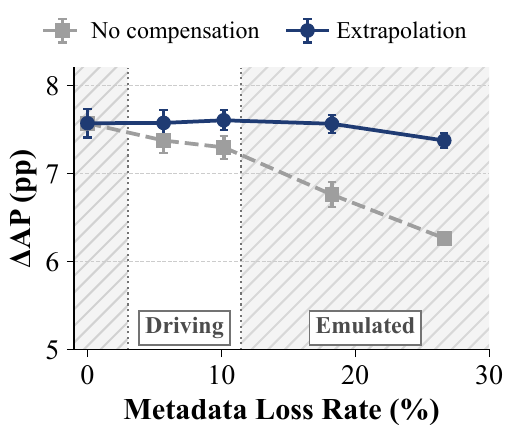}
        \vspace{-8mm}
        \caption{Impact of metadata loss compensation.}
        \label{fig:metaloss_compensation}
    \end{minipage}%
    \hfill
    \begin{minipage}[t]{0.23\textwidth}
        \centering
        \includegraphics[width=\linewidth]{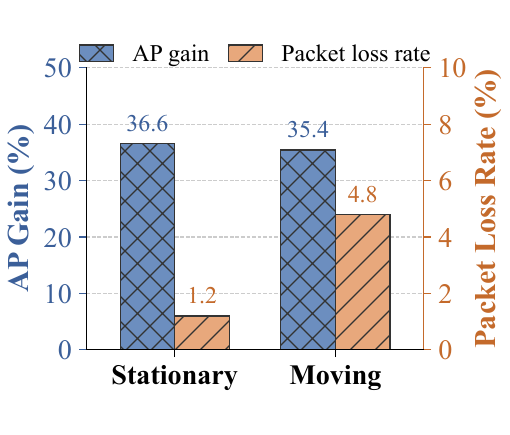}
        \vspace{-8mm}
        \caption{Impact of Mobility (3 vehicles).}
        \label{fig:eval_static_mobility}
    \end{minipage}%
    \hfill
    \begin{minipage}[t]{0.215\textwidth}
        \centering
        \includegraphics[width=\linewidth]{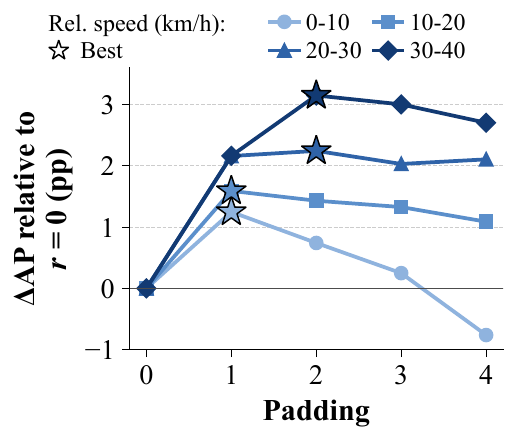}
        \vspace{-8mm}
        \caption{Impact of pad-
        ding level.}
        \label{fig:padding}
    \end{minipage}%
    \hfill
    \begin{minipage}[t]{0.23\textwidth}
        \centering
        \includegraphics[width=\linewidth]{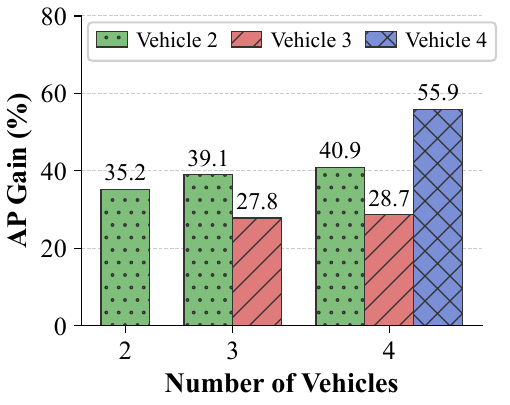}
        \vspace{-8mm}
        \caption{AP gain with increasing vehicles.}
        \label{fig:eval_scale}
    \end{minipage}%
\vspace{-5mm}
\end{figure*}
\subsection{Ablation Study}

\begin{figure}
\subfigure[w/o sched.]{
    \centering
    \includegraphics[width=\columnwidth]{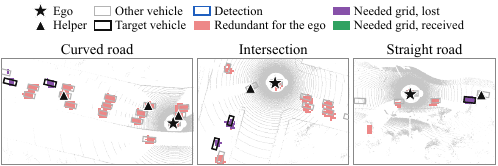}
    \label{fig:bev_detection_no_sched}
 
}
\hfill
\vspace{-4mm}
\subfigure[\sysname]{
    \centering
    \includegraphics[width=\columnwidth]{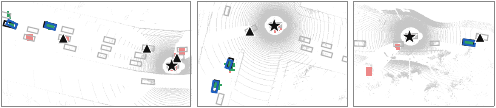}
    \label{fig:bev_detection_cooper}
}
\vspace{-5mm}
\caption{\sysname delivers the grids needed to detect vehicles the ego cannot see (black boxes). With \emph{w/o sched.}, these grids (purple) are lost among redundant ones (red). With \sysname, they arrive (green), enabling vehicle detection~(blue boxes).}
\label{fig:bev_visualize}
\vspace{-9mm}
\end{figure}

\parab{Ablation on Joint Scheduler.}
We evaluate the contribution of each scheduling component by progressively removing its functionality, as shown in~\tabref{tab:eval_ablation}.
\emph{$-$ Net sched.} replaces RB allocation (Phase~3 in \algoref{alg:cooper_schedule_v3}) with random starting subframes.
\emph{$-$ Data sched.} further replaces region-wide visibility ranking and transmitter selection (Phases~1\&2) with random confident grids selected within the Phase~2 resource budget.
\emph{$-$ Resource budget} removes this constraint, allowing each vehicle to share all locally confident grids~\cite{where2comm} at the frame start.
We refer to this setting as \emph{w/o sched.}, as no scheduling component remains.
We also report \textit{delivery efficiency}, defined as the fraction of transmitted bytes received by at least one vehicle.
Without network scheduling, random transmission timing increases contention and causes metadata to miss the scheduling deadline, reducing the amount of selected feature data transmitted from 1.59 to 1.13\,MB.
PLR increases from 5.6\% to 8.2\%, while AP gain drops to 35.8\%.
Removing data scheduling as well introduces redundant grids, increasing data volume by $3.3\times$, raising PLR to 15.5\%, and reducing AP gain to 34.2\%.
%
Finally, \emph{w/o sched.} causes collisions and silence periods (\figref{fig:eval_channel_comparison} in Appendix~\secref{sec:appendix_channel}), raising PLR to 45.6\% and reducing delivery efficiency and AP gain to 58.5\% and 31.8\%, respectively.
The loss remains below the over 90\% observed with dense feature sharing (\figref{fig:motivation_tputNpacketloss_diff}), since confidence-based selection already filters out grids unrelated to objects.
To illustrate the impact on perception, \figref{fig:bev_visualize} shows that, with \emph{w/o sched.}, redundant transmissions from helpers prevent the ego from detecting occluded vehicles, whereas \sysname prioritizes complementary features from helpers and coordinates their delivery to enable detection.

\begin{table}
\centering
\caption{Ablation of \sysname's data-network joint scheduler, removing one more component per row (4 nodes, spatial padding $r=1$).}
\vspace{-3mm}
\label{tab:eval_ablation}
\footnotesize
\begin{tabular*}{\columnwidth}{@{}l@{\extracolsep{\fill}}cccc@{}}
\hline
\textbf{Method} & \textbf{\begin{tabular}[c]{@{}c@{}}Data\\Vol.$^{*}$ (MB)\end{tabular}} & \textbf{\begin{tabular}[c]{@{}c@{}}PLR\\(\%)\end{tabular}} & \textbf{\begin{tabular}[c]{@{}c@{}}Deliv.\\Eff. (\%)\end{tabular}} & \textbf{\begin{tabular}[c]{@{}c@{}}AP\\Gain (\%)\end{tabular}} \\
\hline
\textbf{\sysname} & 1.59 & \textbf{5.6} & \textbf{95.5} & \textbf{41.8} \\
\quad $-$ Net sched. & 1.13 & 8.2 & 93.9 & 35.8 \\
\quad $-$ Data sched. & 3.75 & 15.5 & 85.2 & 34.2 \\
\quad\begin{tabular}[c]{@{}ll@{}}
    $-$ Resource budget \\
    \phantom{$-$} (w/o sched.)
\end{tabular}
& 5.72 & 45.6 & 58.5 & 31.8 \\
\hline
\end{tabular*}

\raggedright\footnotesize $^{*}$Bytes that all four nodes hand to their radios in one run.
\vspace{-3mm}
\end{table}


\parab{Impact of Metadata Loss Compensation.}
Our driving experiments show metadata loss rates of 3.0--11.5\%.
To evaluate higher loss rates, we extend this range through trace-driven emulation (\figref{fig:metaloss_compensation}).
Without compensation, $\Delta \text{AP}$ decreases as metadata loss increases.
In contrast, metadata extrapolation maintains nearly constant $\Delta \text{AP}$, yielding $3.5$\% higher $\Delta \text{AP}$ than no compensation within the measured driving range and recovering $85$\% of the degradation at $27$\% loss.

\subsection{Sensitivity Analysis}
\label{subsec:sensitivity}
In this section, we evaluate \sysname's sensitivity to vehicle mobility, spatial padding, and the number of vehicles.

\parab{Vehicle Mobility.}
To examine how mobility affects \sysname, we compare PLR and AP gain across stationary and driving conditions with three vehicles.
Both runs apply the same scenario with spatial padding $r=1$, the best-performing level for the scenario's relative speed between vehicles (\figref{fig:padding}), 
keeping perception inputs identical to isolate the impact of mobility on the C-V2X channel.
As shown in \figref{fig:eval_static_mobility}, PLR rises from $1.2$\% to $4.8$\% while driving, whereas AP gain drops only from $36.6$\% to $35.4$\%.
This limited AP degradation occurs because missing shared features can fall back to the receiver's local features during fusion, preserving perception accuracy despite mobility-induced losses.

\parab{Spatial Padding for Motion Compensation.}
Beyond channel losses, mobility causes spatial misalignment between the previous frame's metadata used for scheduling and the current frame's transmitted features.
The misalignment grows with the relative speed between vehicles, since a detected vehicle shifts within the sender's grid according to its motion relative to the sender.
Since the field experiment uses fixed perception inputs, we evaluate this effect through trace-driven emulation, varying padding levels~(\secref{sec:design:perception}) $r=0$ to $4$ across four scenarios with relative speeds of 0--40\,km/h.
As absolute AP varies across scenarios, \figref{fig:padding} reports $\Delta \text{AP}$ relative to $r=0$.
Moderate padding improves perception across all speeds, with the best level increasing from $r=1$ below 20\,km/h to $r=2$ at higher speeds, achieving 1.3--3.2\,pp improvement over $r=0$.
Excessive padding, however, reduces $\Delta \text{AP}$, as weakly related neighboring features introduce false detections during fusion.
%

\parab{Perception Scalability.}
We investigate how the number of participating vehicles affects cooperative perception performance.
As more vehicles join, their observations expand the region-wide visibility map and influence feature selection.
\figref{fig:eval_scale} shows the results with varying numbers of vehicles in the same scenario.
With two vehicles, Vehicle~2 achieves a 35.2\% AP gain.
Additional vehicles also benefit, with gains of 28.7\% for Vehicle~3 and 55.9\% for Vehicle~4.
Importantly, these gains do not compromise existing participants' performance.
Vehicle~2 even improves slightly as more vehicles join, benefiting from richer observations.
These results demonstrate that \sysname scales to more vehicles while improving overall perception performance.

\subsection{End-to-end Latency and Overhead}
\label{subsec:e2e_latency_overhead}
\begin{figure}
    \centering
    \includegraphics[width=\columnwidth]{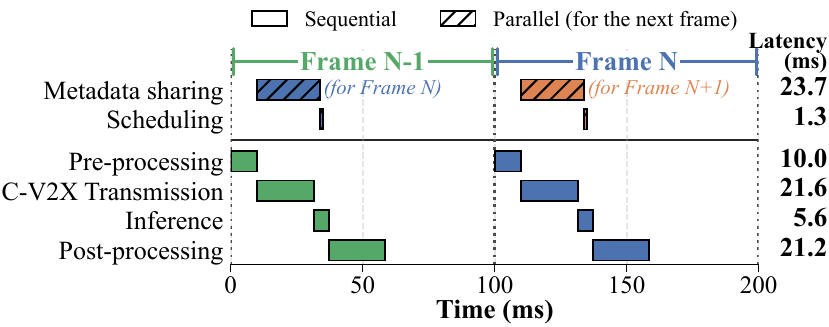}
    \caption{Latency breakdown of \sysname.}
    \label{fig:eval_latency_pipeline}
    \vspace{-4ex}
\end{figure}

\parab{Latency Breakdown.}
\figref{fig:eval_latency_pipeline} breaks down the end-to-end latency of \sysname into \textit{sequential stages} that contribute to latency and 
\textit{parallel stages} that prepare the next frame.
The sequential path takes 58.4\,ms on average (77.2\,ms at the 95th percentile), well within the 100\,ms latency requirement for cooperative perception.
Pre-processing, inference, and post-processing take 10.0, 5.6, and 21.2\,ms (13.3, 9.0, and 36.8\,ms), respectively, leaving room for improvement through software optimization or faster GPUs.
C-V2X transmission takes 21.6\,ms (34.0\,ms) while driving, although packets spend only 1.4\,ms on the air.
Most of this delay comes from radio buffering before transmission in a firmware-selected subframe~(see \secref{sec:discussion}).
Meanwhile, metadata sent with the current frame's features reaches the scheduler in 23.7\,ms (42.0\,ms), and scheduling takes another 1.3\,ms (2.1\,ms).
Since both happen in parallel with the current frame's processing, the next frame's schedule is ready before it begins without adding to end-to-end latency.

\parab{Scheduler Overhead.}
Since the joint scheduling problem is NP-hard, \sysname uses a visibility-based heuristic (\algoref{alg:cooper_schedule_v3}) that avoids exploring all possible sharing combinations.
We report average scheduling time (90th percentile).
In the field, scheduling up to four vehicles takes 1.3\,ms (1.7\,ms) on a battery-powered laptop.
To evaluate scalability, we replay recorded metadata on the same laptop with up to 25 vehicles, where scheduling time grows roughly linearly to 12.4\,ms (13.8\,ms), well below the 100\,ms frame interval.


\section{Discussion}
\label{sec:discussion}

\parab{Radio Hardware Limitations.}
Commercial C-V2X radios~\cite{cohda} select transmission subframes internally
and do not expose explicit time-frequency resource selection to user-space applications.
To work within these constraints, \sysname coordinates when vehicles hand packets to the radio, largely preserving the scheduled transmission order despite internal delays and reducing contention.
Low-level resource control through chipset-level APIs or SDR-based C-V2X stacks would allow finer time-frequency scheduling and cross-layer optimization.

\parab{Multiple Collaborative Regions.}
\sysname currently schedules within a single collaborative region, while neighboring regions may interfere.
Future work could coordinate resources based on regional vehicle density and use buffer zones for smooth region transitions, extending ideas from \textit{AutoCast}~\cite{autocast}.
Sharing perception across region boundaries remains an open challenge.

\parab{Consistency of Distributed Scheduling.}
Although \sysname uses a common GNSS-synchronized deadline and metadata loss compensation, asymmetric metadata reception can still lead to conflicting schedules.
In practice, most metadata losses last only one frame, and loss compensation reduces missing metadata to just 1.6\% of driving frames.
Future work could further improve consistency through deadline-aware cooperative metadata relaying~\cite{gossip_cooper}, allowing vehicles to forward received metadata before the deadline and extrapolate missing updates using shared deterministic rules.





\section{Related Work}



\parab{Cooperative Perception.} 
Extensive research proposes novel deep learning model architectures to improve cooperative perception detection accuracy, typically assuming idealized network conditions~\cite{cooper, fcooper, v2vnet, disconet, cobevt, v2xvit, where2comm}. 
Consequently, these methods are often impractical for real-world deployment, leaving their performance under commercial V2X constraints unquantified. 
Recent cooperative perception systems~\cite{EMP,autocast,Unisense} attempt to reduce data volume by filtering raw sensor data or sharing only the meaningful data. 
However, they remain largely agnostic to the underlying C-V2X characterization, failing to account for critical protocol behaviors like SPS  and silence periods induced by hardware constraints.

\parab{C-V2X Network.}
As the leading V2X technology, C-V2X has been the focus of numerous measurement studies characterizing its performance, ranging from theoretical physical layer limits to application level performance~\cite{CV2X_measure_1,CV2X_measure_2,CV2X_measure_3,CV2X_measure_4,CV2X_measure_5,CV2X_1,cv2x_2,see-v2x}.
While various network optimizations exist, they often require fundamental protocol modifications or non-standard hardware, limiting their deployment capability ~\cite{cv2x_opt_1,cv2x_opt_2,cv2x_opt_3,cv2x_opt_4,cv2x_opt_5,cv2x_opt_6,cv2x_opt_7,cv2x_opt_8}. Ultimately, treating the network and application layers in isolation cannot resolve the gap between the massive throughput demands of cooperative perception and the limited capacity of C-V2X. An application-network co-design is therefore essential to bridge this gap.
\section{Conclusion}

In this paper, we present \sysname, a cooperative perception system designed to overcome the bandwidth and scheduling limitations of commercial C-V2X radios.
Our measurements reveal that existing approaches achieve only 0.34\%--9.08\% perception gains due to redundant data, transmission collisions, and silence periods.
To address these challenges, \sysname jointly selects informative features and coordinates transmissions through a distributed, visibility-aware scheduler.
Our evaluations show that \sysname reduces bandwidth demand to 0.16~Mbps, a $115$--$462\times$ reduction over SoTA methods, while achieving nearly $5\times$ the perception gain of the best baseline and reducing PLR by $94.28$\%.
Field experiments further demonstrate robust performance under mobility and an average end-to-end latency of 58.4~ms, confirming its practicality over commercial C-V2X.

\newpage
\bibliographystyle{abbrvnat}
\bibliography{references.bib}
\balance

\newpage
\appendix

\section{Range of the Collaborative Region}
\label{sec:appendix_distance}

\begin{figure}[t]
    \centering
    \begin{minipage}[t]{0.49\columnwidth}
        \centering
        \includegraphics[width=\linewidth]{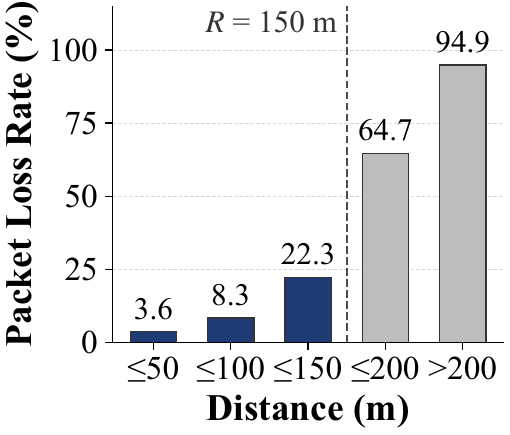}

        \small (a) PLR
    \end{minipage}%
    \hfill
    \begin{minipage}[t]{0.49\columnwidth}
        \centering
        \includegraphics[width=\linewidth]{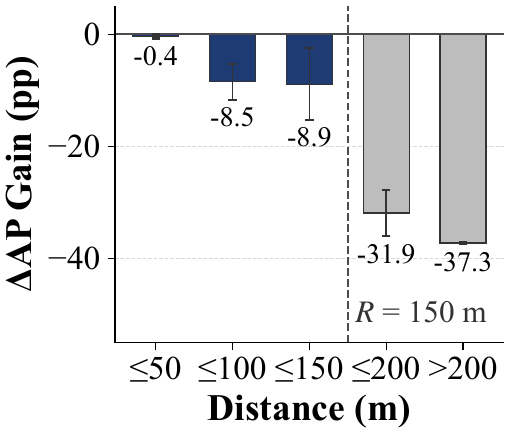}

        \small (b) AP gain change
    \end{minipage}

    \caption{PLR and AP gain 
    versus the distance between vehicles while driving.}
    \label{fig:collaborative_region}
\end{figure}

We set the collaborative region to $R=150$~m based on our driving experiments.
\figref{fig:collaborative_region} shows (a) the PLR and (b) the change in AP gain relative to the same vehicle when stationary, both as a function of the distance between vehicles.
Within 150~m, PLR stays at or below 22.3\%, and AP gain decreases by at most 8.9~pp compared with the stationary case.
Beyond 150~m, PLR rises sharply to 64.7\% at 150--200~m and 94.9\% beyond 200~m, and AP gain decreases by 31.9--37.3~pp.
%


\begin{figure*}[b]
    \centering
    \subfigure{
        \includegraphics[width=\columnwidth]{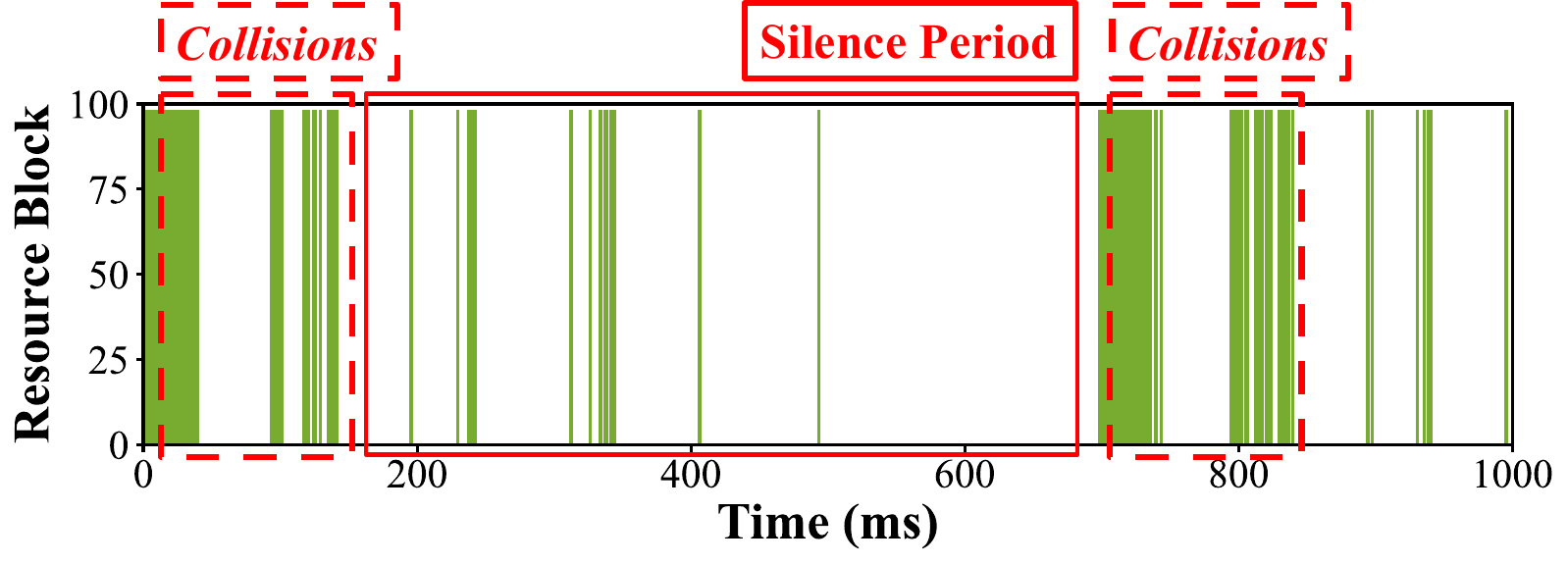}
        \includegraphics[width=\columnwidth]{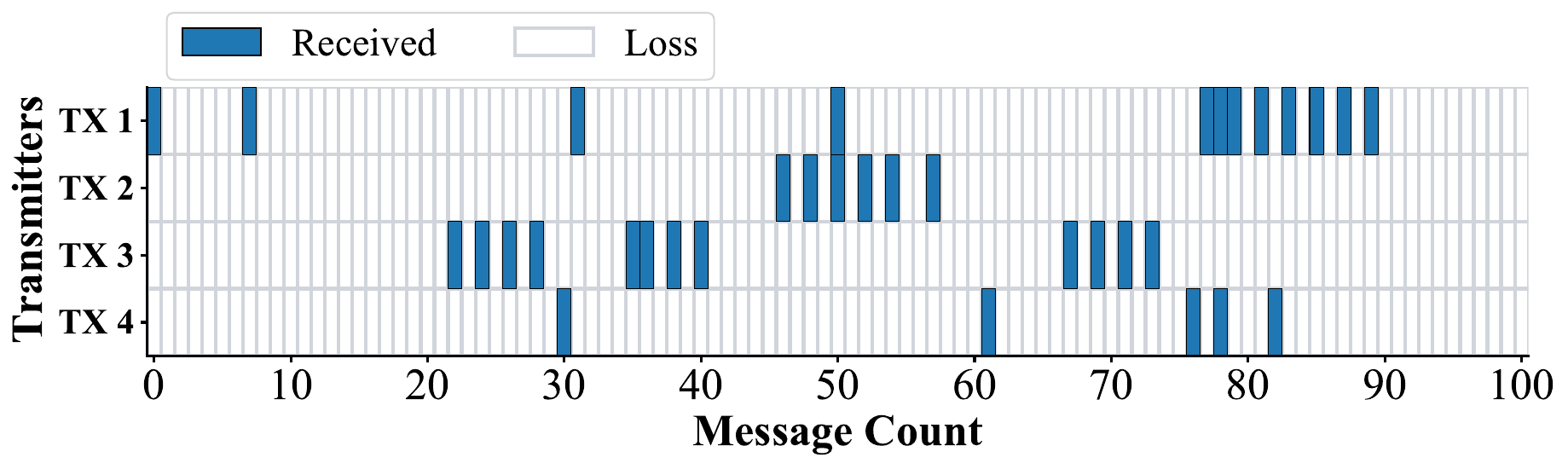}
    }

    \vspace{-4mm}

    \subfigure{
        \includegraphics[width=\columnwidth]{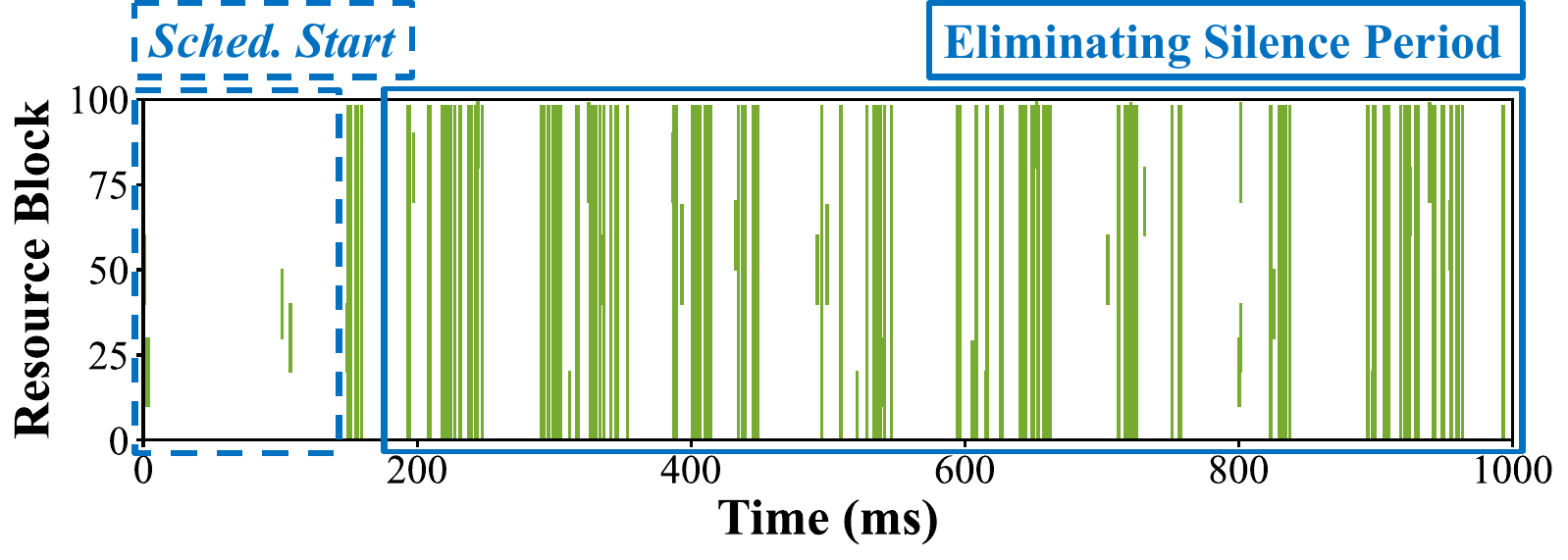}
        \includegraphics[width=\columnwidth]{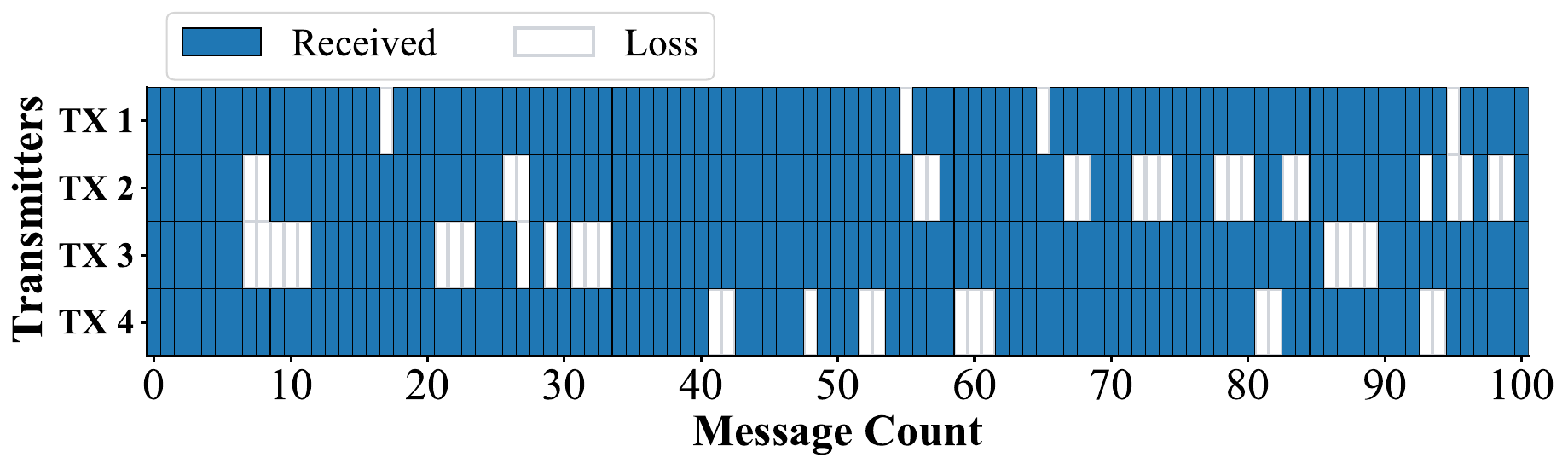}
    }

    \vspace{-3mm}
    \caption{Channel Status Comparison. Upper: w/o sched. Lower: \sysname.
    }
    \label{fig:eval_channel_comparison}
\end{figure*}

\section{Channel Occupancy Status}
\label{sec:appendix_channel}

To examine how transmissions occupy the channel, we capture the over-the-air C-V2X transmissions with a USRP-based sniffer.
\figref{fig:eval_channel_comparison} shows the resource blocks occupied over consecutive frames and the number of messages each transmitter sends, delivers, and loses.
The upper plots show vehicles that share all of their confident grids~(\emph{w/o sched.}), and the lower plots show \sysname.
When vehicles share all of their confident grids, every vehicle starts transmitting at the frame start, regardless of the network state or the grids that other vehicles already share.
These redundant bursts exceed the channel capacity, so overlapping transmissions collide.
The radios also enter silence periods, in which several vehicles stop transmitting at the same time while the channel stays idle.
As a result, most messages are either lost in collisions or never transmitted.
In contrast, \sysname sends only the grids selected by the scheduler, and each vehicle transmits in its allocated subframes instead of bursting at the frame start.
The radios therefore do not enter silence periods, and the message counts show that the transmitters deliver their messages largely without collisions.

\end{document}